\documentclass[11pt]{article}
\usepackage[letterpaper,margin=1in]{geometry}
\usepackage[T1]{fontenc}
\usepackage{lmodern,microtype,amsmath,amssymb,amsthm,mathtools}
\usepackage{booktabs,array,tabularx,float,enumitem,needspace}
\usepackage[dvipsnames]{xcolor}
\definecolor{linkblue}{RGB}{25,75,130}
\usepackage{tikz}
\usetikzlibrary{arrows.meta,calc,decorations.markings}
\definecolor{figaccent}{RGB}{186,48,32}
\tikzset{
	figbase/.style={font=\small, line cap=round, line join=round},
	vtx/.style={circle, draw=black, line width=0.5pt, fill=white, minimum size=5.4pt, inner sep=0pt},
	mvtx/.style={vtx, fill=black},
	ctr/.style={rectangle, draw=black, line width=0.5pt, fill=white, minimum size=6.6pt, inner sep=0pt},
	hedge/.style={draw=black!38, line width=0.45pt},
	medge/.style={draw=black, line width=0.6pt, dash pattern=on 2.6pt off 1.7pt},
	tedge/.style={draw=figaccent, line width=1.4pt},
	adj/.style={draw=black!60, line width=0.5pt, dash pattern=on 0.6pt off 1.4pt},
	region/.style={draw=black!40, line width=0.4pt, rounded corners=4pt, fill=black!5},
	midarrow/.style={postaction={decorate}, decoration={markings,
			mark=at position #1 with {\arrow{Stealth[length=5pt,width=4pt]}}}},
	midarrow/.default=0.56,
}
\usepackage[colorlinks=true,linkcolor=linkblue,urlcolor=linkblue,citecolor=linkblue,
pdfauthor={Arjan Cornelissen, Amin Shiraz Gilani, Fran\c{c}ois Le Gall, Subhasree Patro, Xingyu Zhou},
pdftitle={Improved Quantum Triangle Finding via Graph Collision}]{hyperref}
\newtheorem{theorem}{Theorem}[section]
\newtheorem*{restatedmain}{Theorem~\ref{thm:main} (restated)}
\newtheorem{lemma}[theorem]{Lemma}
\newtheorem{corollary}[theorem]{Corollary}
\newtheorem{proposition}[theorem]{Proposition}
\theoremstyle{definition}\newtheorem{definition}[theorem]{Definition}
\numberwithin{equation}{section}
\floatstyle{ruled}\newfloat{algorithm}{tbp}{loa}\floatname{algorithm}{Algorithm}
\newenvironment{steps}{\begin{enumerate}[label=\arabic*:,font=\footnotesize,leftmargin=1.9em,labelsep=.5em,itemsep=1pt,topsep=3pt,parsep=0pt]}{\end{enumerate}}
\newcommand{\bibdoi}[1]{doi:~\href{https://doi.org/#1}{\nolinkurl{#1}}}
\newcommand{\bibarxiv}[1]{arXiv:~\href{https://arxiv.org/abs/#1}{\nolinkurl{#1}}}
\newcommand{\Oh}{\widetilde O}
\newcommand{\E}{\mathbb E}
\newcommand{\ind}{\mathbf 1}

\DeclareMathOperator{\vol}{vol}
\setlist{itemsep=0.25em,topsep=0.5em}
\allowdisplaybreaks
\AddToHook{cmd/thebibliography/after}{\setlength{\itemsep}{0pt}}
\title{\Large Improved Quantum Triangle Finding via Graph Collision}
\author{Arjan Cornelissen\thanks{University of Cambridge. \href{mailto:ajcornelissen@outlook.com}{\texttt{ajcornelissen@outlook.com}}} \qquad
	Amin Shiraz Gilani\thanks{University of Maryland. \href{mailto:asgilani@umd.edu}{\texttt{asgilani@umd.edu}}} \qquad
	Fran\c{c}ois Le Gall\thanks{Nagoya University. \href{mailto:legall@math.nagoya-u.ac.jp}{\texttt{legall@math.nagoya-u.ac.jp}}}\\[.4em]
	Subhasree Patro\thanks{Eindhoven University of Technology. \href{mailto:s.patro@tue.nl}{\texttt{s.patro@tue.nl}}} \qquad
	Xingyu Zhou\thanks{The University of British Columbia. \href{mailto:zxingyu@cs.ubc.ca}{\texttt{zxingyu@cs.ubc.ca}}}}
\date{}
\begin{document}
	\maketitle
	\begin{abstract}
		Triangle finding has played a central role in the development of quantum query algorithms, particularly those based on quantum walks and learning graphs. For an $n$-vertex graph given by an adjacency matrix oracle, the best previous quantum query exponent was $5/4$, first achieved by Le~Gall (FOCS~2014) and subsequently by Carette, Lauri\`ere, and Magniez (STACS~2017).
		
		We give a quantum algorithm that finds a triangle or determines that none exists using $\Oh(n^{5/4-\delta})$ queries for some constant $\delta>0$. We obtain this improvement by combining recent advances in graph collision with the combinatorial structure of triangle finding. In particular, we introduce two natural variants of graph collision and give efficient quantum algorithms for both.
	\end{abstract}
	
	\begin{quote}
		\small\setlength{\parskip}{0pt}\setlength{\parindent}{1.5em}\noindent
		\textbf{AI statement.}
		We used GPT Astra~6 to investigate whether the improved graph collision algorithm of Cornelissen et al.~\cite{CGKLPZ} could lead to an improved quantum query algorithm for triangle finding. This led us to reduce triangle finding to the variant of graph collision introduced in Section~\ref{subsec:collision} and to adapt their algorithm to this variant.
		
		Once we had the main idea of the proof, we used GPT Astra~6.2 to simplify the construction and refine the exposition. We used GPT Astra~6.3 for the final revisions to the manuscript.
		
		For ease of exposition, we present the simplest proof we found that improves upon the exponent $5/4$. We maintain a \href{https://github.com/arriopolis/graph-collision-triangle-detection/blob/main/exponents.md}{public record of the successive bounds}, including further improvements obtained separately using GPT Astra~6.3.
	\end{quote}
	\clearpage
	\tableofcontents
	\clearpage
	
	\section{Introduction}
	
	In the triangle finding problem, we are given query access to the adjacency matrix of a simple undirected graph $G$ on $n$ vertices. The goal is to find three pairwise adjacent vertices or determine that no such triple exists. We study the bounded error quantum query complexity of this problem.
	
	A straightforward application of Grover's algorithm gives a quantum query upper bound of $O(n^{3/2})$. Szegedy~\cite{Sze03} reduced this bound to $\Oh(n^{10/7})$ using combinatorial arguments. Magniez, Santha, and Szegedy~\cite{MSS07} further reduced it to $\Oh(n^{13/10})$ using quantum walks. Belovs~\cite{Bel12} introduced learning graphs and obtained an $O(n^{35/27})$ query algorithm. Lee, Magniez, and Santha~\cite{LMS13} refined this approach to obtain an $O(n^{9/7})$ query algorithm, while Jeffery, Kothari, and Magniez~\cite{JKM13} achieved the same exponent using nested quantum walks.
	
	In 2014, Le Gall~\cite{LG} exploited the combinatorial structure of unweighted graphs to obtain a query bound of $\Oh(n^{5/4})$. Carette, Lauri\`ere, and Magniez~\cite{CLM17} removed the logarithmic factors using extended learning graphs. Kintali~\cite{Kin26} reduced the resulting $O(n^{5/4})$ bound by a subpolynomial factor of $2^{\Omega(\log^* n)}$.
	
	On the lower bound side, Cornelissen, Gilani, and Zhou~\cite{CGZ26} proved that triangle finding requires $\Omega(n^{13/12})$ quantum queries, improving on the elementary $\Omega(n)$ bound.
	
	In this work, we obtain a quantum query upper bound with exponent strictly below $5/4$ for triangle finding on arbitrary graphs.
	
	\begin{theorem}\label{thm:main}
		There is a quantum algorithm for triangle finding on simple undirected graphs with $n$ vertices that succeeds with probability at least $2/3$ on every input and uses $\Oh(n^{5/4-\delta})$ queries to the adjacency matrix, where $\delta=1/7328$.
	\end{theorem}
	
	Theorem~\ref{thm:main} gives a polynomial separation between the quantum query complexities of triangle finding and Boolean matrix product verification (BMPV). In BMPV, we are given three Boolean $n\times n$ matrices $A,B,C$ and must decide whether $C$ is the Boolean product of $A$ and $B$. Gilani, Le~Gall, and Zhou~\cite[Theorem~1.2]{GLZ26} proved that BMPV requires $\Omega(n^{5/4})$ quantum queries. It follows that even for tripartite graphs, deciding whether \emph{every} edge belongs to a triangle requires polynomially more quantum queries than deciding whether \emph{some} edge belongs to a triangle.\footnote{The lower bound of Gilani, Le~Gall, and Zhou~\cite[Theorem~1.2]{GLZ26} holds even when $B=A^\top$ and $C$ is the all-ones matrix. Let $G$ be a tripartite graph with parts $U=\{u_1,\ldots,u_n\}$, $V=\{v_1,\ldots,v_n\}$ and $W=\{w_1,\ldots,w_n\}$. Include all edges between $U$ and $V$, and let $G(u_i,w_k)=G(v_i,w_k)=A_{ik}$. Each edge incident to $w_k$ belongs to a triangle $u_iv_iw_k$, and $u_iv_j$ belongs to a triangle if and only if $(AA^\top)_{ij}=1$. Each adjacency query to $G$ requires at most one query to $A$.}
	
	Our starting point is \emph{graph collision}, introduced by Magniez, Santha, and Szegedy~\cite{MSS07} as a subroutine for triangle finding. The graph on $\eta$ vertices is known, and we may query whether a vertex is marked. The goal is to decide whether some edge has two marked endpoints. Their algorithm uses $O(\eta^{2/3})$ queries. Cornelissen, Gilani, Kintali, Le~Gall, Patro, and Zhou~\cite{CGKLPZ} improved this bound to $\Oh(\eta^{92/139})$ and then to $\Oh(\eta^{11/17})$.
	
	Can an improvement over the exponent $2/3$ for graph collision lead to an improvement over the exponent $5/4$ for triangle finding? We show that it suffices to adapt the simpler of the two algorithms of Cornelissen et al.~\cite{CGKLPZ}, which has exponent $92/139$.
	
	The difficulty is that graph collision assumes that the graph is known, whereas in triangle finding we have only query access to it. This motivates our first variant, \emph{graph collision with edge queries}. We use this variant when both endpoints of the desired edge have few marked neighbors. When one endpoint has many marked neighbors, we use a second variant of graph collision in which we \emph{list all edges with two marked endpoints}.
	
	In both variants, the query bound depends on the number of such edges. We exploit the combinatorial structure of triangle finding to bound this number on average over the graph collision instances arising in our algorithm.
	
	\Needspace{6\baselineskip}
	\subsection{Technical overview}\label{subsec:overview}
	
	Using the idea of color coding introduced by Alon, Yuster, and Zwick~\cite{AYZ95}, we may assume that $G$ is tripartite with parts $W,U,V$ of size $n$ each. Throughout the paper, for a triangle $(w,u,v)\in W\times U\times V$, we refer to $w$ as its \emph{center} and to $u,v$ as its \emph{base vertices}.
	
	Fix $w\in W$ and let $G(i,j)$ denote the $(i,j)$ entry of the adjacency matrix of $G$. To find a triangle containing $w$, we seek $u\in U$ and $v\in V$ such that $G(w,u)G(w,v)G(u,v)=1$. Let $M_w$ denote the set of neighbors of $w$, which we regard as marked. If we knew the graph between $U$ and $V$, we could use ordinary graph collision to decide whether it contains an edge with two marked endpoints. The difficulty is that we also need to query $G(u,v)$.
	
	\paragraph{How can we use graph collision when the edges are unknown?}
	Suppose we restrict our search for the base vertices to a known subset of $U\times V$. Let $H$ be the bipartite graph of these pairs. Knowing that $uv\in E(H)$ leaves open whether $uv\in E(G)$. 
	
\begin{figure}[H]
		\centering
		\begin{minipage}[c]{0.35\textwidth}
			\centering
			\begin{tikzpicture}[figbase]
				\foreach \i/\y in {1/2.6,2/1.95,3/1.3,4/0.65,5/0} {
					\coordinate (u\i) at (0,\y);
					\coordinate (v\i) at (3.0,\y);
				}
				\coordinate (w) at (1.5,3.75);
				\foreach \a/\b in {u1/v2,u3/v3,u3/v5,u4/v2,u5/v4,u5/v5} \draw[hedge] (\a) -- (\b);
				\foreach \a/\b in {u1/v1,u2/v1,u4/v4} \draw[medge] (\a) -- (\b);
				\draw[tedge] (w) -- (u2) -- (v3) -- cycle;
				\node[ctr] at (w) {};
				\node[above=2.5pt] at (w) {$w$};
				\foreach \i in {1,2,4} \node[mvtx] at (u\i) {};
				\foreach \i in {3,5}   \node[vtx]  at (u\i) {};
				\foreach \i in {1,3,4} \node[mvtx] at (v\i) {};
				\foreach \i in {2,5}   \node[vtx]  at (v\i) {};
				\node[left=3pt]  at (u2) {$u$};
				\node[right=3pt] at (v3) {$v$};
				\node[below=4pt] at (u5) {$U$};
				\node[below=4pt] at (v5) {$V$};
			\end{tikzpicture}
		\end{minipage}\hfill
		\begin{minipage}[c]{0.63\textwidth}
			\caption{\small Graph collision with edge queries. Filled circles are neighbors of $w$ in $G$, and the lines between $U$ and $V$ represent edges of $H$. Any of the four marked edges suffices for ordinary graph collision. The three dashed edges are absent from $G$, so only $uv$ completes a triangle with $w$.}\label{fig:edge-queries} 
		\end{minipage}
	\end{figure}
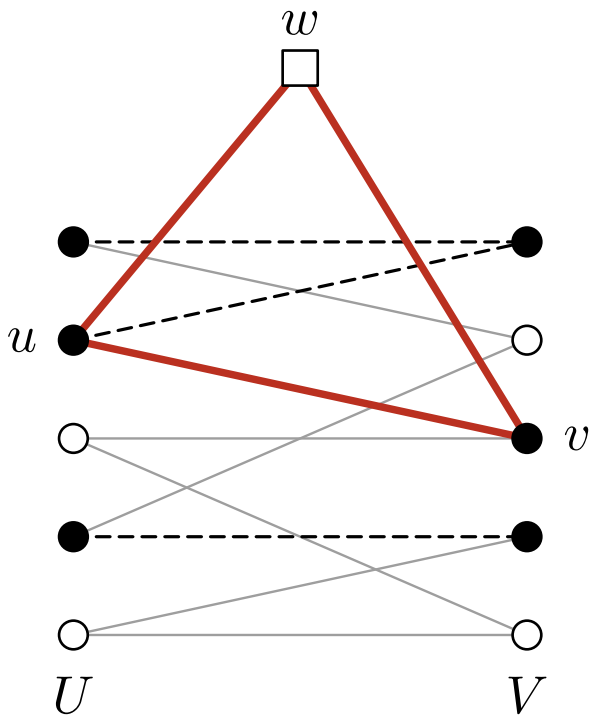

	An edge $uv$ of $H$ is \emph{marked} if $u,v\in M_w$. Ordinary graph collision asks whether $H$ contains a marked edge, whereas we need to decide whether it contains a marked edge $uv$ with $G(u,v)=1$. We call this problem \emph{graph collision with edge queries} (Figure~\ref{fig:edge-queries}).
	
	We use quantum search over pairs of samples of size $a$, one from $U$ and one from $V$. For fixed samples and a known graph $H$ of pairs between them, we adapt the graph collision algorithm of Cornelissen et al.~\cite{CGKLPZ} to search for a triangle.
	
	Let $m_H(M_w)$ denote the number of marked edges of $H$, including those with $G(u,v)=0$. For the search over centers, it suffices to bound
	\[
	\Oh\!\left(\sqrt{n\left(a^{2\alpha}+\frac1n\sum_{w\in W}m_H(M_w)\right)}\right),
	\qquad \alpha=92/139<2/3,
	\]
	on every triangle-free input. We derive this bound in Section~\ref{subsec:low} using graph composition~\cite{Corn25} to average the squared costs over $w$. If the average number of marked edges is $\Oh(a^{2\alpha})$, the search costs $\Oh(\sqrt n\,a^\alpha)$ queries, matching the cost of searching over $n$ instances of ordinary graph collision.
	
	\paragraph{How can we reduce the average number of marked edges?}
	If we include all pairs, every center could have $a^2$ marked edges even in a graph without triangles. A pair is marked for exactly those centers that are common neighbors of its two vertices. Thus the more a pair contributes to the average, the more likely a random sample of centers is to contain a common neighbor.
	
	Following Le Gall~\cite{LG}, we sample a uniform subset $X\subseteq W$ of size $x$ and learn the neighbors in $X$ of each sampled vertex in $U$ and $V$. To find a triangle centered in $X$, we use quantum search over sampled pairs $u,v$ with a common neighbor in $X$ to find one with $G(u,v)=1$.
	
	Let $H_X$ be the graph of all pairs in $U\times V$ with no common neighbor in $X$, and let $H$ be its restriction to the two samples. As we show in Section~\ref{subsec:preprocess}, with high probability, each pair in $H_X$ has $O(n\log n/x)$ common neighbors in $W$. Thus each of the at most $a^2$ edges of $H$ is marked for an $O(\log n/x)$ fraction of the centers. The average number of marked edges is therefore $\Oh(a^2/x)$, as desired for $x\ge a^{2-2\alpha}$.
	
	\paragraph{Why is this average insufficient?}
	Fix a triangle $(w,u,v)$ with $uv\in E(H)$. For the center $w$, the \emph{marked degree} of a vertex in $H$ is the number of its neighbors in $H$ that belong to $M_w$. Our algorithm for graph collision with edge queries (Section~\ref{subsec:collision}) detects a triangle if both $u$ and $v$ have marked degree $O(a^{2\alpha-1})$. However, even when the average number of marked edges over all centers is small, one of these degrees can be as large as $a$.
	
	Suppose $w$ is adjacent to just one vertex $u$ in $U$ and to every vertex in $V$, and no other center has any neighbors. Let $uv$ be the only edge of $G$ between $U$ and $V$. If $w\notin X$ and we sample both $u$ and $v$, then $H$ has $a$ marked edges for $w$ and none for any other center. The average is only $a/n$, yet $u$ has marked degree $a$ and belongs to the unique triangle (Figure~\ref{fig:star}(a)).
	
	Now fix a triangle with base edge $uv$ in $H_X$ and condition on sampling both $u$ and $v$. If a base vertex has marked degree $d$ in $H_X$, the expected number of its other marked neighbors in the sample is at most $ad/n$. Let $y=\lceil a^{2-2\alpha}\rceil$. For $d\le n/y$ we have $ad/n\le a/y\le a^{2\alpha-1}$. Thus if both marked degrees in $H_X$ are at most $n/y$, both vertices satisfy the required bound in $H$ with constant probability.
	
	\paragraph{How can a large marked degree help us find a triangle?}
	Suppose instead that $u$ has more than $n/y$ marked neighbors in $H_X$. The same choice of $y$ now gives us a way to identify $u$ as a possible base vertex. An independent uniform sample $Y\subseteq V$ of size $y$ contains a marked neighbor of $u$ with probability at least $1-e^{-1}$. In our example, every vertex of $V$ is such a neighbor, although only $v$ completes the triangle.
	
	We search over pairs of larger samples from $U$ and $V$. Let $C$ denote the sample from $V$ and suppose the two samples contain $u$ and $v$, respectively. Le Gall's inner quantum walk~\cite{LG} searches for a smaller sample containing both base vertices. Our inner walk keeps $C$ fixed and varies a subset $T$ of size $y$ within the sample from $U$.
	
	Among the marked vertices of $T$, we retain those adjacent in $H_X$ to a marked vertex of $Y$. If $Y$ contains such a neighbor of $u$, the inner walk need only find a $T$ containing $u$. We then search $C$ for a vertex that forms a triangle with $w$ and a retained vertex (Figure~\ref{fig:star}(b)).
	
	\begingroup
	\setlength{\intextsep}{6pt}
	\begin{figure}[H]
		\centering
		\begin{tikzpicture}[figbase,yscale=0.82]
			\begin{scope}
				\foreach \i in {1,...,7} \coordinate (au\i) at (0,{3.6-0.6*(\i-1)});
				\foreach \i in {1,...,7} \coordinate (av\i) at (3.0,{3.6-0.6*(\i-1)});
				\foreach \i in {1,...,6} \coordinate (ac\i) at ({0.6+0.72*(\i-1)},5.0);
				\coordinate (aw) at (4.96,5.0);
				\draw[region] (-0.3,0.35) rectangle (0.3,2.65);
				\draw[region] (2.7,0.35) rectangle (3.3,2.65);
				\draw[region, dashed, fill=none] (0.3,4.72) rectangle (3.04,5.28);
				\node[anchor=east] at (0.25,5.0) {$X$};
				\foreach \i in {1,2,3,4,6,7} \draw[adj] (aw) -- (av\i);
				\foreach \i in {3,4,6} \draw[medge] (au3) -- (av\i);
				\draw[tedge] (aw) -- (au3) -- (av5) -- cycle;
				\foreach \i in {1,...,6} \node[ctr, draw=black!55] at (ac\i) {};
				\node[ctr] at (aw) {};
				\node[above=2.5pt] at (aw) {$w$};
				\node[anchor=west] at (5.2,5.0) {$W$};
				\foreach \i in {1,2,4,5,6,7} \node[vtx] at (au\i) {};
				\node[mvtx] at (au3) {};
				\foreach \i in {1,...,7} \node[mvtx] at (av\i) {};
				\node[anchor=east] at (-0.36,2.4) {$u$};
				\node[anchor=west] at (3.68,1.2) {$v$};
				\node[below=4pt] at (au7) {$U$};
				\node[below=4pt] at (av7) {$V$};
				\node at (2.2,-0.95) {(a)};
			\end{scope}
			\begin{scope}[xshift=7.6cm]
				\foreach \i in {1,...,7} \coordinate (bu\i) at (0,{3.6-0.6*(\i-1)});
				\foreach \i in {1,...,7} \coordinate (bv\i) at (3.0,{3.6-0.6*(\i-1)});
				\coordinate (bw) at (4.96,5.0);
				\draw[region] (-0.3,2.12) rectangle (0.3,3.88);
				\draw[region] (2.7,2.12) rectangle (3.3,3.88);
				\draw[region] (2.7,-0.25) rectangle (3.3,2.05);
				\node at (0,4.18) {$T$};
				\node[anchor=west] at (3.38,3.55) {$Y$};
				\node[anchor=west] at (3.38,0.3) {$C$};
				\draw[medge] (bu3) -- (bv3);
				\foreach \i in {1,2,4,6,7} \draw[medge] (bu3) -- (bv\i);
				\draw[tedge] (bw) -- (bu3) -- (bv5) -- cycle;
				\node[ctr] at (bw) {};
				\node[above=2.5pt] at (bw) {$w$};
				\foreach \i in {1,2,4,5,6,7} \node[vtx] at (bu\i) {};
				\node[mvtx] at (bu3) {};
				\foreach \i in {1,...,7} \node[mvtx] at (bv\i) {};
				\node[anchor=east] at (-0.36,2.4) {$u$};
				\node[anchor=west] at (3.38,1.2) {$v$};
				\node at (2.2,-0.95) {(b)};
			\end{scope}
		\end{tikzpicture}
		\caption{\small Why a large marked degree is both an obstacle and an advantage. (a) Only the marked edges of $H$ are shown. Although the average number of marked edges over all centers is $a/n$, the vertex $u$ has marked degree $a$. (b) Every vertex of $V$ is a marked neighbor of $u$ in $H_X$. Thus $Y$ helps us identify $u$ even when it misses $v$. We then search for $v$ in $C$.}\label{fig:star}
	\end{figure}
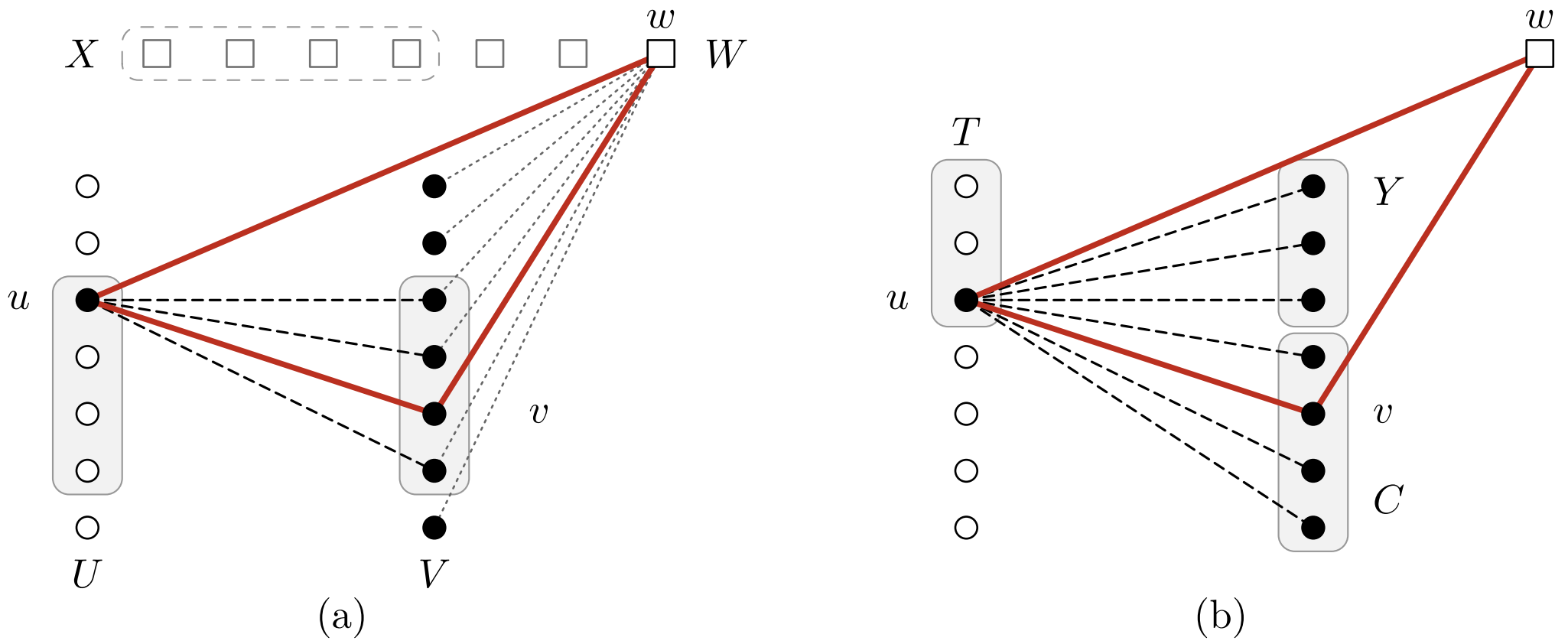
	\endgroup
	
	We run both searches without knowing the marked degrees in advance, repeating the second with $U$ and $V$ interchanged.
	
	\paragraph{How do we find the vertices of $T$ to retain?}
	Finding all marked vertices of $T$ directly would cost $y$ queries per center. We can do better because the vertices we wish to retain are precisely the endpoints in $T$ of the marked edges of $H_X$ between $T$ and $Y$.
	
	Our second variant of graph collision asks us to \emph{list all marked edges} of a known graph. In Section~\ref{subsec:listing}, we give a quantum algorithm for this problem whose query complexity depends on the length of the list. Since $|T|=|Y|=y$, the same argument as before bounds the average list length over all centers by $\Oh(y^2/x)$. For $x$ polynomially larger than $y$, the average squared query cost is then polynomially smaller than $y^2$.
	
	When a vertex enters $T$, we reuse information from the initial list to reduce the average cost of deciding whether to retain it.
	
	We also need to determine which pairs to consider without spending $x$ queries per vertex. We use Boolean matrix--vector multiplication~\cite{JKM12} to identify the edges of $H_X$ between $T$ and $Y$. For the final search between $T$ and $C$, a smaller sample of centers suffices.
	
	\paragraph{Where does the improvement over $n^{5/4}$ come from?}
	The two samples of size $a$ contain a fixed pair of base vertices with probability $(a/n)^2$. Quantum search over the samples therefore multiplies the cost of searching over centers by $n/a$. Since $x\ge y$ and $y=a^{2-2\alpha}$ up to rounding, the contribution of graph collision is
	\[
	\Oh\!\left(\frac{n}{a}\cdot\sqrt n\,a^\alpha\right)
	=\Oh\!\left(\frac{n^{3/2}}{a^{1-\alpha}}\right)
	=\Oh\!\left(\frac{n^{3/2}}{\sqrt y}\right).
	\]
	As we show in Section~\ref{subsec:high}, the final search between $T$ and $C$ also contributes $\Oh(n^{3/2}/\sqrt y)$ queries. Thus, to improve the exponent $5/4$, we need $y$ polynomially larger than $\sqrt n$.
	
	For $\alpha=2/3$, even $y=\sqrt n$ requires $a=n^{3/4}$. Since $x\ge y$, learning the neighbors in $X$ of the $2a$ sampled vertices already costs $2ax\ge 2n^{5/4}$ queries.
	
	For fixed $y$, a smaller exponent $\alpha$ lets us decrease $a$ without increasing either search cost. With $\alpha=92/139$, we can take $y$ polynomially larger than $\sqrt n$ while keeping $a$ below $n^{3/4}$. The savings in $2ax$ allow us to take $x$ polynomially larger than $y$, reducing the average cost of listing marked edges. In Section~\ref{sec:balance}, we choose the parameters so that all costs are polynomially smaller than $n^{5/4}$.
	
	\Needspace{6\baselineskip}
	\subsection{Organization}
	Section~\ref{sec:accounting} introduces the notation and preliminary results used throughout the paper. Section~\ref{sec:local-proofs} presents quantum algorithms for two variants of graph collision. Section~\ref{sec:triangle} presents our quantum algorithm for triangle finding and proves Theorem~\ref{thm:main}.
	
	\paragraph{Concurrent work.} We learned that Fr\'ed\'eric Magniez has also obtained an improved quantum query algorithm for triangle finding.
	
	\section{Preliminaries}\label{sec:accounting}
	
	\paragraph{Notation.}
	Let $\log$ denote the binary logarithm. In asymptotic bounds we take logarithmic factors to be at least one. We round sample sizes to integers and state the size inequalities for sufficiently large $n$. For the remaining values of $n$, query all $\binom n2$ pairs of vertices of the input graph.
	
	For a finite set $S$, let $\binom{S}{r}$ denote the family of subsets of $S$ of size $r$. For a graph $H$, let $V(H)$ and $E(H)$ denote its vertex and edge sets. Let $N_H(u)=\{v:uv\in E(H)\}$ be the neighborhood of $u$. Let $H[S]$ denote the graph induced by $S\subseteq V(H)$. If $H$ is bipartite and $S,T$ are subsets of opposite parts, let $H[S,T]$ denote the bipartite graph with parts $S,T$ and edge set $\{uv\in E(H):u\in S,\ v\in T\}$.
	
	Let $H(u,v)$ denote the $(u,v)$ entry of the adjacency matrix of $H$. With vertices in a fixed order, let $H(u,S)$ denote the row $(H(u,v))_{v\in S}$ and $H(S,T)$ the matrix $(H(u,v))_{u\in S,v\in T}$. Throughout, let a \emph{known graph} be one whose adjacency matrix can be determined from the available information without further queries.
	
	\subsection{Triangle finding}\label{subsec:triangle-prelim}
	
	Let $G$ be a simple undirected graph on $n$ vertices, and let $G(i,j)$ denote the $(i,j)$ entry of its adjacency matrix. In \emph{triangle finding}, the algorithm must return three distinct vertices $i,j,k$ with $G(i,j)=G(j,k)=G(k,i)=1$ or determine that no such triple exists. In \emph{triangle detection}, the algorithm need only decide whether such a triple exists. A bounded error algorithm must succeed with probability at least $2/3$ on each input. We allow adjacency queries in superposition. Computation on previously obtained data is free.
	
	We reduce triangle finding in arbitrary graphs to triangle detection in tripartite graphs. We first construct a tripartite graph that contains a triangle if and only if $G$ does. We then show how to recover a triangle using an algorithm for triangle detection. See also Cornelissen, Gilani, and Patro~\cite[Lemma~3.4]{CGP26} for a similar reduction from finding to detection.
	
	The construction uses the idea behind color coding, introduced by Alon, Yuster, and Zwick~\cite{AYZ95}. The idea is to look for a triangle whose vertices have three distinct colors. Here we can represent all three choices of color for every vertex simultaneously. Let $W,U,V$ be three disjoint copies of the vertex set of $G$, one for each color. For vertices $i,j$ of $G$, join the copy of $i$ in one part to the copy of $j$ in another part exactly when $G(i,j)=1$. Each adjacency query to this graph takes at most one query to $G$. Every triangle of $G$ has a copy with one vertex in each part. Conversely, a triangle in the tripartite graph gives three pairwise adjacent vertices of $G$. These vertices are distinct because $G$ has no loops.
	
	\begin{lemma}[From detection to finding]\label{lem:detection-to-finding}
		Suppose a bounded error quantum algorithm detects a triangle in any tripartite graph with $n$ vertices in each part using $Q(n)$ adjacency queries. Then there is a bounded error quantum algorithm for triangle finding in a simple undirected graph on $n$ vertices using $\Oh(Q(n))$ adjacency queries.
	\end{lemma}
	\begin{proof}
		Run the detection algorithm on the tripartite graph constructed above. If it rejects, return that no triangle exists. Otherwise, maintain a subset of each part, initially the entire part. We show that, whenever all answers are correct, the three current subsets contain a triangle.
		
		Choose a subset of size greater than one and divide it into two halves whose sizes differ by at most one. Run the detection algorithm on the first half together with the two other current subsets. If it accepts, keep the first half. If it rejects, keep the second half, since every triangle in the current graph must then use a vertex in the second half. Repeat until each subset contains one vertex. Verify the three edges and return the corresponding vertices of the original graph if all three edges are present. Otherwise return that no triangle exists.
		
		We simulate each restricted graph by deleting all edges incident to discarded vertices. Thus each part still has $n$ vertices, and each adjacency query takes at most one query to $G$. Each part is halved at most $\lceil\log n\rceil$ times, so the total number of calls is at most $1+3\lceil\log n\rceil$. Independent repetitions and majority vote reduce the error of each call to at most $1/(3(1+3\lceil\log n\rceil))$. A union bound gives total error at most $1/3$, and the total query complexity is $\Oh(Q(n))$.
	\end{proof}
	
	By Lemma~\ref{lem:detection-to-finding}, it suffices to solve triangle detection. Henceforth, let $G$ denote a tripartite graph with parts $W,U,V$ of size $n$ each.
	
	For a triangle $(w,u,v)\in W\times U\times V$, let $w$ denote its \emph{center}, $uv$ its \emph{base edge}, and $u,v$ its \emph{base vertices}. A search with a \emph{fixed center} $w\in W$ asks whether there is a triangle containing $w$. Let $M_w=\{i\in U\cup V:G(w,i)=1\}$ denote the set of vertices marked by $w$. Let a \emph{base pair} be any $(u,v)\in U\times V$. The pair forms a triangle with $w$ if and only if $u,v\in M_w$ and $G(u,v)=1$.
	
	Let $U$ be the left part and $V$ the right part unless we explicitly interchange their roles. For any edge between the two parts, let its \emph{left endpoint} and \emph{right endpoint} be its vertices in the left and right parts, respectively.
	
	\subsection{Graph collision}\label{subsec:collision-prelim}
	
	In graph collision, we are given a known simple undirected graph $H$ and query access to $x_v\in\{0,1\}$ for each $v\in V(H)$. Let $\mathbf{x}=(x_v)_{v\in V(H)}$ and let $M=\{v\in V(H):x_v=1\}$ be the set of \emph{marked vertices}. The task is to decide whether there is an edge $uv\in E(H)$ with $x_ux_v=1$. Let the \emph{marked edges} be the edges of $H$ with both endpoints in $M$, and let $m_H(M)=|E(H[M])|$ denote their number. Thus graph collision asks whether $m_H(M)>0$.
	
	For $v\in V(H)$, let $\deg_H(v)=|N_H(v)|$ and $\ell_H(v,M)=|N_H(v)\cap M|$ denote the \emph{ordinary degree} and \emph{marked degree} of $v$, respectively. Both degrees are defined whether or not $v$ is marked.
	
	Let $\vol_H(M)=\sum_{v\in M}\deg_H(v)$ denote the \emph{marked volume} of $H$ with respect to $M$. Each marked edge contributes twice to the sum of the marked degrees over $M$, so $\sum_{v\in M}\ell_H(v,M)=2m_H(M)$. Summing over all vertices counts each edge once for each of its marked endpoints, giving $\sum_{v\in V(H)}\ell_H(v,M)=\vol_H(M)$.
	
	For a subgraph $H'$ of $H$, the marked vertices are those in $M\cap V(H')$. In particular, $m_{H'}(M)=|\{uv\in E(H'):u,v\in M\}|=m_{H'}(M\cap V(H'))$.
	
	For a fixed center $w\in W$, let $H$ be a known bipartite graph whose edges specify the base pairs under consideration. Let $x_i=G(w,i)$ for each vertex $i$ of $H$. A marked edge $uv$ of $H$ gives two neighbors of $w$. To determine whether they form a triangle with $w$, we also need to know whether $G(u,v)=1$. This motivates the following problem.
	
	\Needspace{10\baselineskip}
	\begin{definition}[Graph collision with edge queries]\label{def:edge-queries}
		Let $H$ be a known bipartite graph on at most $\eta$ vertices. Let $z=(\mathbf{x},\mathbf{y})$ denote the input, where $\mathbf{x}\in\{0,1\}^{V(H)}$ and $\mathbf{y}\in\{0,1\}^{E(H)}$. The algorithm has query access to $x_v$ for each $v\in V(H)$ and to $y_{uv}$ for each $uv\in E(H)$. The task is to decide whether there exists an edge $uv\in E(H)$ such that $x_ux_vy_{uv}=1$.
	\end{definition}
	
	The quantity $m_H(M)$ counts all marked edges, including those with $y_{uv}=0$. A negative input can therefore have $m_H(M)>0$. If $y_{uv}=1$ for every $uv\in E(H)$, the problem reduces to ordinary graph collision on $H$, as introduced in \cite[Section~4.2]{MSS07}. In the triangle algorithm, $y_{uv}=G(u,v)$.
	
	We will also need the complete list of marked edges. Given $H$ and query access to $(x_v)_{v\in V(H)}$, the required output is $E(H[M])$ in a fixed order. This makes the output a deterministic function of the input, including when the list is empty. When $H$ is bipartite with left part $U$ and right part $V$, we sometimes retain only $\{u\in U:\exists v\in V,\ uv\in E(H[M])\}$, the set of left endpoints of marked edges.
	
	\paragraph{Neighborhood sampling.}
	Both algorithms in Section~\ref{sec:local-proofs} use a variant of the neighborhood sampling argument of~\cite[Lemma~3.5]{CGKLPZ}. We sample vertices and delete all edges incident to a vertex with a sampled marked neighbor. A vertex with many marked neighbors is likely to lose all its incident edges. The following lemma bounds the expected marked volume of the remaining graph and the probability of deleting a fixed edge.
	
	\begin{lemma}[Deleting edges after sampling vertices]\label{lem:sample-delete}
		Let $H$ be a known graph on $\eta\ge1$ vertices with marked set $M$. Let $v_1,\ldots,v_s$ be $s\ge1$ independent uniform samples from $V(H)$. Let $N_{\mathrm{samp}}=\bigcup_{i:\,v_i\in M}N_H(v_i)$, and let $H_{\mathrm{rem}}$ be the spanning subgraph of $H$ with $E(H_{\mathrm{rem}})=\{uv\in E(H):u,v\notin N_{\mathrm{samp}}\}$. Then $\E\vol_{H_{\mathrm{rem}}}(M)=O(\eta^2/s)$. For every $uv\in E(H)$, the probability that $uv$ is deleted is at most $\frac{s}{\eta}(\ell_H(u,M)+\ell_H(v,M))$.
	\end{lemma}
	\begin{proof}
		The sampled marked vertices determine $N_{\mathrm{samp}}$ and hence $H_{\mathrm{rem}}$ without further queries. For a vertex $v$, let $j=\ell_H(v,M)$. If $v\in N_{\mathrm{samp}}$, then all its incident edges are deleted. Otherwise at most $j$ marked neighbors remain. Since $v\notin N_{\mathrm{samp}}$ precisely when none of its marked neighbors was sampled,
		\[
		\mathbb E\ell_{H_{\mathrm{rem}}}(v,M) \le j\left(1-\frac{j}{\eta}\right)^s \le je^{-sj/\eta}\le\frac{\eta}{es}.
		\]
		Summing over $v$ proves the volume bound. An edge $uv$ is deleted only if a sampled vertex is a marked neighbor of $u$ or $v$. A union bound over the $s$ samples gives the second assertion.
	\end{proof}
	
	\subsection{Graph composition}\label{subsec:composition-prelim}
	
	The cost of a collision search depends on the triangle center $w$. Following Cornelissen, Gilani, and Patro~\cite[Sections~2.2--2.4 and~3]{CGP26clique}, we use the adversary bound to average the squared costs over all centers, even when only one center belongs to a triangle. Lemma~\ref{lem:load} lets us choose the transitions used to find a fixed triangle. Lemma~\ref{lem:bit-vector} bounds the cost of loading a vector of Boolean function values containing few ones, even when the cost of evaluating each function depends on the input.
	
	\subsubsection{Database updates and witness sizes}
	
	We specialize the state conversion and decision problems of~\cite[Definitions~2.3 and~2.11]{CGP26clique} to binary inputs and classical data. Let $[P]$ denote the indicator of $P$.
	
	\begin{definition}[Databases and witnesses]\label{def:database}
		Let $D$ denote the input domain. On input $z=(z_i)_i\in D$, the \emph{database} at label $v$ is $(v,\sigma_v(z))$, where $\sigma_v(z)$ is the tuple stored at $v$. For an update from $\sigma$ to $\sigma'$, let $\mathcal P\subseteq D\times D$ denote the set of input pairs on which we require the witness identity below. A \emph{negative witness} $(\psi_{z,i})_i$ and a \emph{positive witness} $(\phi_{z',i})_i$ consist of vectors in a common inner product space satisfying
		\begin{equation}\label{eq:update-factor}
			\sum_{i:z_i\ne z'_i}\langle\psi_{z,i},\phi_{z',i}\rangle
			=[\sigma(z)=\sigma(z')]-[\sigma'(z)=\sigma'(z')]
		\end{equation}
		for every $(z,z')\in\mathcal P$. Their sizes are $w_-(z)=\sum_i\|\psi_{z,i}\|^2$ and $w_+(z')=\sum_i\|\phi_{z',i}\|^2$. An input may occur in either position.
		
		For a decision problem with negative and positive domains $D_0,D_1$, a \emph{dual adversary solution} consists of witnesses satisfying
		\begin{equation}\label{eq:decision-factor}
			\sum_{i:z_i\ne z'_i}\langle\psi_{z,i},\phi_{z',i}\rangle=1
			\qquad (z\in D_0,\ z'\in D_1).
		\end{equation}
	\end{definition}
	
	Unless stated otherwise, we require~\eqref{eq:update-factor} for all pairs of inputs, so $\mathcal P=D\times D$. In Lemma~\ref{lem:load}, the set of pairs can be smaller and depends on the transition.
	
	By the general adversary bound~\cite{HLS07,Rei11,LMRSS11}, such a solution gives a bounded error algorithm using $O\bigl(\sqrt{\max_{z\in D_0}w_-(z)\,\max_{z'\in D_1}w_+(z')}\bigr)$ queries. Rescaling the witnesses by reciprocal factors preserves the constraints. We usually normalize $w_+$ to be $\Oh(1)$ and keep the dependence of $w_-$ on the input until we have averaged over the samples.
	
	Appending the input entry $z_i$ to $\sigma$ gives
	\[
	[\sigma(z)=\sigma(z')]-[(\sigma(z),z_i)=(\sigma(z'),z'_i)]
	=[\sigma(z)=\sigma(z')][z_i\ne z'_i].
	\]
	Thus we can use the basis vector $|\sigma(z)\rangle$ at position $i$ in both witnesses for $z$ and zero elsewhere. Both sizes are one. Reversing any update only requires negating the negative witness~\cite[Proposition~2.6]{CGP26clique}.
	
	\subsubsection{Composition and averaging}\label{subsec:composition}
	
	We represent the search by a directed acyclic graph whose vertices are database labels and whose edges are transitions. The graph, the tuples at its labels, the updates along its edges and the conditions on transitions to the sink specify the graph composition instance. Each label records the stage and the choices retained so far, such as the sampled sets. All paths reaching a label on the same input must give the same tuple. For each positive input $z'$, we fix a solution and distribute unit weight over paths from the source to the sink that find it. These weights define a unit flow $\theta_{z'}$, with $\theta_{z'}(e)$ the total weight of paths using transition $e$. We compare this flow with the sampling probabilities.
	
	In his analysis of learning graphs, Belovs~\cite{Bel12} introduced the notion of \emph{speciality} to quantify how much the flow concentrates on a subset of the transitions in a stage. We use \emph{density} to extend this notion to arbitrary sampling distributions and nonnegative flows.
	
	\begin{definition}[Density relative to sampling]\label{def:density}
		For nonnegative weights $\theta,\mu$ on a finite set of transitions or databases, a \emph{density bound} for $\theta$ relative to $\mu$ is a number $\rho\ge0$ such that $\theta(e)\le\rho\mu(e)$ for every $e$. The \emph{density} is the least such bound, or $+\infty$ if none exists.
	\end{definition}
	
	Suppose $\mu$ is uniform over the $N$ transitions of a stage and $\theta$ distributes one unit of flow uniformly over $M$ of them. The density is then $(1/M)/(1/N)=N/M$. For symmetric flows, this ratio is precisely the speciality of the stage as defined by Belovs~\cite[Section~2.3]{Bel12distinct}.
	
	If we sample a center uniformly but send all flow through a fixed center, the density is $n$. More generally, conditioning on an event of probability $p>0$ costs a factor of at most $1/p$ in density. As in~\cite[Proposition~2.15]{CGP26clique}, we average negative witness sizes over the original sampling distribution.
	
	The next lemma specializes generalized graph composition~\cite[Theorem~5.7]{Corn25} to these databases. As in the proof of~\cite[Theorem~3.3]{CGP26clique}, the flow makes the intermediate terms cancel. Here we specify the flow directly. For a transition $e$, we require~\eqref{eq:update-factor} only for pairs $(z,z')$ for which the flow on the positive input $z'$ assigns positive weight to $e$.
	
	\begin{lemma}[Composition of database updates]\label{lem:load}
		Consider a decision problem with domains $D_0,D_1$ and a finite directed acyclic graph with a source, a sink and transitions partitioned into stages $\mathcal E_j$. The source tuple is constant. Let $E_v(z,z')=[\sigma_v(z)=\sigma_v(z')]$ at each label $v$ except the sink, where $E_v=0$. For every $z'\in D_1$, let $\theta_{z'}$ be a nonnegative unit flow from the source to the sink with total weight at most one in each stage. Each transition to the sink has a Boolean condition that must hold on $z'$ if the transition carries flow.
		
		For each $e=(v,v')$, suppose there are local witnesses satisfying~\eqref{eq:update-factor} with right hand side $E_v(z,z')-E_{v'}(z,z')$ for every $z\in D_0$ and every $z'\in D_1$ with $\theta_{z'}(e)>0$. The negative witness for $z$ must be the same for all such $z'$. Let its size be $w_{-,e}(z)$, and suppose the local positive witness size is at most one.
		
		Choose weights $\mu(e)>0$ and density bounds $\rho_j>0$ such that $\theta_{z'}(e)\le\rho_j\mu(e)$ for all $e\in \mathcal E_j$ and $z'\in D_1$. Let $A_j(z)=\sum_{e\in \mathcal E_j}\mu(e)w_{-,e}(z)$. Then there is a dual adversary solution in which stage $j$ contributes at most one to $w_+(z')$ and at most $\rho_j A_j(z)$ to $w_-(z)$. The bounded error query complexity is
		\[
		O\!\left(\sum_j\sqrt{\rho_j\max_{z\in D_0} A_j(z)}\right).
		\]
	\end{lemma}
	\begin{proof}
		For $e\in \mathcal E_j$, multiply the local negative witness by $\sqrt{\rho_j\mu(e)}$ and the local positive witness by $\theta_{z'}(e)/\sqrt{\rho_j\mu(e)}$, using zero if $\theta_{z'}(e)=0$. Take the direct sum over transitions. For $z\in D_0$ and $z'\in D_1$, the left hand side of~\eqref{eq:decision-factor} becomes
		\[
		\sum_{e=(v,v')}\theta_{z'}(e)\bigl(E_v(z,z')-E_{v'}(z,z')\bigr)=1.
		\]
		Flow conservation cancels the coefficient of every internal label. The source contributes one and the sink contributes zero.
		
		The negative contribution of stage $j$ is $\rho_j A_j(z)$. Its positive contribution is at most
		\[
		\sum_{e\in \mathcal E_j}\frac{\theta_{z'}(e)^2}{\rho_j\mu(e)}
		\le\sum_{e\in \mathcal E_j}\theta_{z'}(e)\le1.
		\]
		Reciprocal rescaling within each stage balances the two bounds at $\sqrt{\rho_j\max_{z\in D_0} A_j(z)}$. Stages with zero bound contribute zero to the constraint and may be omitted. The squared norms add over stages, giving the query bound.
	\end{proof}
	
	For a transition to the sink, we use decision witnesses for its Boolean condition, which must be false on every negative input consistent with the stored tuple. Tensoring the witnesses with $|\sigma_v(z)\rangle$ on input $z$ gives the required factor $E_v(z,z')$. This also lets us choose the local computation separately for each stored tuple without summing its cost over the possible tuples.
	
	\paragraph{Sampling subsets.}
	If the subset and the input determine the database, the database need not record which element was inserted. In the following sampling procedure, this reduces the density by a factor equal to the size of the completed subset.
	
	\begin{lemma}[Sampling a subset containing a fixed element]\label{lem:insert-subset}
		Let $|A|=\eta$, $u_*\in A$ and $1\le r\le\eta/2$. Choose $S$ uniformly in $\binom{A}{r-1}$, then $i$ uniformly in $A\setminus S$. Conditional on $i=u_*$, the densities of $S$, $(S,i)$ and $S\cup\{i\}$ relative to their unconditional distributions are $\eta/(\eta-r+1)\le2$, $\eta$ and $\eta/r$, respectively.
	\end{lemma}
	\begin{proof}
		By symmetry, $\Pr[i=u_*]=1/\eta$. Under this conditioning, $S$ is uniform among the $(r-1)$-subsets avoiding $u_*$ and $S\cup\{i\}$ is uniform among the $r$-subsets containing $u_*$. The respective fractions of such subsets are $(\eta-r+1)/\eta$ and $r/\eta$. To see why the density drops by a factor of $r$, observe that each completed subset containing $u_*$ can be obtained in $r$ equally likely ways, exactly one of which inserts $u_*$ last.
	\end{proof}
	
	\subsubsection{Loading function values}
	
	To \emph{load} $f(z)$ is to append it to the stored tuple. We need exact witness identities even when we compute $f$ with bounded error.
	
	\begin{lemma}[Loading a function value]\label{lem:loading}
		Let $f$ be a function from a domain $D$ of binary strings to a finite set. If a bounded error quantum algorithm computes $f$ with at most $q$ queries, there are witnesses of size $O(q)$ on both sides satisfying
		\[
		\sum_{i:z_i\ne z'_i}\langle\psi_{z,i},\phi_{z',i}\rangle
		=[f(z)\ne f(z')]\qquad(z,z'\in D).
		\]
		Equivalently, we can take $w_+=O(1)$ and $w_-=O(q^2)$.
	\end{lemma}
	\begin{proof}
		By~\cite[Theorems~1.1 and~3.4]{LMRSS11}, the filtered $\gamma_2$ norm of the matrix $([f(z)\ne f(z')])_{z,z'\in D}$ with filters $([z_i\ne z'_i])_{z,z'\in D}$ is $O(q)$. Its factorization gives the displayed witnesses. For $q>0$, multiply the negative witnesses by $\sqrt q$ and divide the positive ones by $\sqrt q$. For $q=0$, $f$ is constant and zero witnesses suffice.
	\end{proof}
	
	Tensoring with $|\sigma(z)\rangle$ gives~\eqref{eq:update-factor} for $\sigma\mapsto(\sigma,f)$. We may copy a deterministic function of the stored data and retain it while reversing the update. For successive updates, the witness sizes add by direct sum~\cite[Theorem~2.9]{CGP26clique}.
	
	Proposition~2.18 of~\cite{CGP26clique} gives symmetric witness bounds for loading a vector of Boolean functions. We adapt the sparse learning argument of~\cite[Theorem~2.19]{CGP26clique} from learning the entries of a binary string to learning the values of these functions. In Section~\ref{subsec:listing} they indicate which vertices belong to marked edges. The cost of certifying a zero depends on the vertex and the input.
	
	\begin{lemma}[Loading a vector of Boolean values]\label{lem:bit-vector}
		Let $f_1,\ldots,f_r$ be Boolean functions on a common domain $D$, with $r\ge1$. Suppose each $f_i$ has a dual adversary solution with positive witness size at most one and negative witness size at most $b_i(z)$ when $f_i(z)=0$. Let $B(z)=\sum_{i:f_i(z)=0}b_i(z)$. For every $\lambda>0$ there is a single update loading $(f_i(z))_{i=1}^r$ such that, for every integer $k\ge1$ and every $z$ with at most $k$ ones in this vector,
		\[
		w_-(z)=O\!\left(k(B(z)+\lambda)\right),\qquad
		w_+(z)=O\!\left(\log r+B(z)/\lambda\right).
		\]
	\end{lemma}
	\begin{proof}
		For entry $i$, let $p_i(z)=(f_1(z),\ldots,f_{i-1}(z))$ and $t=1+\sum_{j<i}f_j(z)$. Let $\psi$ and $\phi$ denote the negative witness of $f_i$ on a zero and its positive witness on a one, respectively. In two orthogonal copies of the witness space, use the following vectors, each tensored with $|p_i(z)\rangle$.
		\[
		\begin{array}{c|cc}
			& \text{negative} & \text{positive}\\ \hline
			f_i(z)=0 & \sqrt t\,\psi\oplus0 & 0\oplus\psi/\sqrt\lambda\\
			f_i(z)=1 & 0\oplus\sqrt\lambda\,\phi & \phi/\sqrt t\oplus0
		\end{array}
		\]
		Take the direct sum over $i$. When $f_i(z)=f_i(z')$, the contribution is zero by orthogonality. At the first index where the values differ, the prefixes agree, so the scale factors cancel and~\eqref{eq:decision-factor} gives one in either order. Later prefixes are orthogonal. This proves~\eqref{eq:update-factor} for loading the vector.
		
		A zero contributes at most $t b_i(z)$ to $w_-$ and $b_i(z)/\lambda$ to $w_+$. The $j$th one contributes at most $\lambda$ and $1/j$, respectively. Summing and using $t\le k+1$ proves both bounds for the same update.
	\end{proof}
	
	We use a version of the \textsc{SearchAll} procedure of Jeffery, Kothari, and Magniez~\cite[arXiv version, Corollary~2.3]{JKM12} that stops after a given number of successes.
	
	\begin{lemma}[Repeated quantum search]\label{lem:repeated-search}
		Let $r,k\ge1$ be integers. Let $S$ be a known set of at most $r$ positions in a binary string given by query access. After each success, a fixed rule removes the position found and possibly others from $S$ without further queries. A bounded error quantum algorithm uses $\Oh(\sqrt{rk})$ queries to find successive positions containing a one until it has found $k$ or all remaining positions contain zeros.
	\end{lemma}
	\begin{proof}
		Use quantum search~\cite{BHMT}, doubling the number of queries allowed in each round and verifying each position found. If $j>0$ ones remain, a call finds one within $\Oh(\sqrt{r/j})$ queries with high probability. If none remain, it reports this after $\Oh(\sqrt r)$ queries. By repetition and a union bound, these guarantees hold for all calls with probability at least $2/3$, since there are at most $r+1$ calls.
		
		Suppose these guarantees hold and there are $\ell\le k$ successes. At the start of the $i$th successful call, all $\ell-i+1$ positions found from then on are still present. The successful calls therefore cost $\Oh(\sqrt r\sum_{j=1}^{\ell}j^{-1/2})=\Oh(\sqrt{r\ell})$. Allowing one final unsuccessful search, we can cap the total at $\Oh(\sqrt{rk})$ queries.
	\end{proof}
	
	\begin{lemma}[Learning a sparse string]\label{lem:sparse}
		For every $r\ge1$, a single update loads any $z\in\{0,1\}^r$ with $w_+(z)=O(1)$ and $w_-(z)=O(r(1+|z|))$, where $|z|$ is the number of ones in $z$.
	\end{lemma}
	\begin{proof}
		Theorem~2.19 of~\cite{CGP26clique} gives $w_+=O(r)$ and $w_-=O(1+|z|)$. Divide the positive witnesses by $\sqrt r$ and multiply the negative ones by $\sqrt r$.
	\end{proof}
	
	In particular, a uniform sample of $r$ positions from a string of length $\eta$ with $k$ ones has $rk/\eta$ ones in expectation. Its average negative witness size is $O(r+r^2k/\eta)$.
	
	\paragraph{Boolean matrix--vector multiplication.}\label{par:boolean-product}
	We specialize the Boolean matrix multiplication algorithm of Jeffery, Kothari, and Magniez~\cite[arXiv version, Section~4.1]{JKM12} to a single row and a known right operand. Let $M\in\{0,1\}^{x\times y}$ be known, with $1\le y\le x$, and let $a\in\{0,1\}^{1\times x}$ be given by a query oracle. A bounded error quantum algorithm computes the Boolean product
	\[
	(a\odot M)_j=\bigvee_{i=1}^{x}(a_i\land M_{ij}),\qquad 1\le j\le y,
	\]
	using $\Oh(\sqrt{xy})$ queries to $a$.
	\begin{proof}
		Let $J$ be the set of undetermined output positions, initially all $y$ columns. Search for an $i$ with $a_i=1$ among the rows of $M$ that have a one in some column of $J$. On finding such an $i$, set the output to one at every $j\in J$ with $M_{ij}=1$ and remove these columns from $J$. If the search finds no such $i$, set all remaining outputs to zero and stop.
		
		Since $M$ is known, we can update the set of rows to search without queries. Each success removes the row found from all future searches and determines at least one entry of the output. Lemma~\ref{lem:repeated-search} with $r=x$ and $k=y$ gives the bound.
	\end{proof}
	
	\subsubsection{Search with a Boolean condition}
	
	Suppose that we search several lists $A_v$, each subject to a Boolean condition $g_v$. If $g_v(z)=0$, we can rule out every candidate in $A_v$ without further queries. Thus, once we account for evaluating the conditions, only the lengths of the lists with $g_v(z)=1$ contribute to the negative witness bound.
	
	\begin{lemma}[Search with a Boolean condition]\label{lem:condition}
		Let a fixed database specify a list $A_v$ for each $v$ in a finite set $\mathcal I$. Suppose bounded error quantum algorithms compute the Boolean functions $g_v$ and $f_{u,v}$ with at most $q\ge1$ and $O(1)$ queries, respectively. Then $\bigvee_{v\in\mathcal I}(g_v\land\bigvee_{u\in A_v}f_{u,v})$ has a dual adversary solution with $w_+=O(1)$ and
		\[
		w_-(z)=O\!\left(q^2|\mathcal I|+\sum_{v\in\mathcal I:\,g_v(z)=1}|A_v|\right).
		\]
	\end{lemma}
	\begin{proof}
		Apply Lemma~\ref{lem:loading} and Boolean composition~\cite[Propositions~2.13 and~2.14]{CGP26clique}. On a positive input $z'$, choose a pair $(u,v)$ with $u\in A_v$ and $g_v(z')f_{u,v}(z')=1$ and use the positive witnesses for $g_v$ and $f_{u,v}$. On a negative input take the direct sum over $v$. If $g_v(z)=0$, use its negative witness of size $O(q^2)$. Otherwise all $f_{u,v}(z)$ vanish, so their negative witnesses together cost $O(|A_v|)$.
	\end{proof}
	
	\subsection{Amortized nested quantum walks}\label{subsec:nested-walk}
	
	In Section~\ref{subsec:high}, we search over a center and a sample of vertices. The cost of changing the sample depends on the center. We use the following special case of the amortized nested quantum walk of Cornelissen, Gilani, and Patro~\cite[Theorem~3.3]{CGP26clique}.
	
	In Lemma~\ref{lem:load}, we choose a flow for each positive input and bound the positive witness size only on transitions carrying flow. For the nested walk, we need this bound for every update along an inner edge. On a negative input, we can still average the negative witness sizes over the edges traversed by a step of the walk in stationarity.
	
	\begin{lemma}[Two levels of quantum walk search]\label{lem:nested-walk}
		Let the outer walk be the simple random walk on a complete graph with vertex set $I$, and for each $i\in I$ let the inner walk be the simple random walk on a connected regular graph with vertex set $V_i$ and spectral gap at least $\delta>0$. Each pair $(i,v)$ with $v\in V_i$ has a database $D_{i,v}(z)$ and a Boolean marking predicate. Call $i$ marked if some $(i,v)$ is marked. Fix $0<\varepsilon_0,\varepsilon_1\le1$. Whenever a marked pair exists, suppose at least an $\varepsilon_0$ fraction of $I$ is marked and, for every marked $i$, at least an $\varepsilon_1$ fraction of $V_i$ is marked.
		
		Suppose the following operations have positive witness size $\Oh(1)$.
		\begin{itemize}
			\item \emph{Setup} loads $D_{i,v}$ from the empty database.
			\item \emph{Update} changes $D_{i,v}$ to $D_{i,v'}$ along an inner edge $vv'$.
			\item \emph{Checking} decides whether $(i,v)$ is marked, given $D_{i,v}$.
		\end{itemize}
		Setup and update must satisfy~\eqref{eq:update-factor} on all input pairs, with the positive bound on every input. For checking we require the positive bound only at marked pairs. On an input $z$ with no marked pair, let $\mathcal S(z),\mathcal U(z),\mathcal C(z)$ be the respective mean negative witness sizes. Take $i$ uniformly in $I$, then a uniform vertex of $V_i$ for setup and checking or a uniform edge for the update. Orient each edge arbitrarily and use the inverse update in the other direction.
		
		Deciding whether a marked pair exists has a dual adversary solution with
		\[
		w_+(z')=\Oh(1),\qquad
		w_-(z)=\Oh\!\left(
		\frac{\mathcal S(z)}{\varepsilon_0}+
		\frac{\mathcal U(z)}{\varepsilon_0\varepsilon_1\delta}+
		\frac{\mathcal C(z)}{\varepsilon_0\varepsilon_1}\right).
		\]
	\end{lemma}
	\begin{proof}
		The database at the outer vertex $i$ is the state
		\[
		\frac{1}{\sqrt{|V_i|}}\sum_{v\in V_i}|v\rangle|D_{i,v}(z)\rangle.
		\]
		Preparing this state averages both witness sizes over $v$. An outer step reverses the preparation at $i$ and repeats it at $j$~\cite[Proposition~2.6 and Theorems~2.8 and~2.9]{CGP26clique}. By regularity, the average negative witness size of the outer update is $2\mathcal S(z)$. Its positive witness size is $\Oh(1)$ on every edge.
		
		For the phase change at a marked pair, let $D=D_{i,v}$ and let $m$ denote the marking predicate at $(i,v)$. The required difference of inner products is $2[D(z)=D(z')][m(z)\ne m(z')]$. Use two orthogonal copies of the decision witnesses, one per order of the predicate values, and tensor with $\sqrt2\,|D(z)\rangle$ as in~\cite[Theorem~2.12]{CGP26clique}, using the normalization of~\eqref{eq:decision-factor}.
		
		In~\cite[Theorem~3.3]{CGP26clique}, the negative contributions are the stationary averages, with a factor of two for setup. Since the spectral gap of the outer walk is constant, the positive contributions for the outer update, inner update and check have respective multipliers bounded up to constants by
		\[
		\frac{1}{\varepsilon_0},\qquad
		\frac{1}{\varepsilon_0\varepsilon_1\delta},\qquad
		\frac{1}{\varepsilon_0\varepsilon_1}.
		\]
		Dividing the positive vectors by the square roots of these factors and multiplying the negative vectors by the same amounts gives the result. Setup needs no rescaling.
	\end{proof}
	
	For the inner walk we use the Johnson graph $J(D,k)$ on $\binom{D}{k}$. A step swaps a uniform element of the current subset with a uniform element of its complement. The stationary distribution is uniform and the spectral gap is $|D|/(k(|D|-k))$ for $1\le k<|D|$~\cite[Theorem~2.1]{CGP26clique}.
	
	\section{Graph collision}\label{sec:local-proofs}
	
	In this section, we give quantum algorithms for the two variants of graph collision defined in Section~\ref{subsec:collision-prelim}. In Section~\ref{subsec:collision}, we decide whether there is a marked edge $uv$ with $y_{uv}=1$. In Section~\ref{subsec:listing}, we list all marked edges of a known bipartite graph.
	
	\subsection{Graph collision with edge queries}\label{subsec:collision}
	
	Recall from Section~\ref{subsec:collision-prelim} that $\ell_H(u,M)$ counts the marked neighbors of $u$ and $m_H(M)$ counts all marked edges, including those with $y_{uv}=0$. For the search in Section~\ref{subsec:low}, it suffices to detect a marked edge $uv$ with $y_{uv}=1$ when both $u$ and $v$ have few marked neighbors. The bound on the negative witness size accounts for all $m_H(M)$ marked edges.
	
	\Needspace{9\baselineskip}
	\begin{lemma}[Graph collision with edge queries]\label{lem:local}
		Let $H$ be a known bipartite graph on at most $\eta$ vertices, let $\alpha=92/139$, and let $\tau=c_0\eta^{2\alpha-1}$ for a constant $c_0>0$. For each input, let $M$ denote its set of marked vertices. Let $D_0$ consist of all inputs on which $y_{uv}=0$ for every marked edge $uv$. Let $D_1$ consist of all inputs with a marked edge $uv$ satisfying $y_{uv}=1$ and $\max\{\ell_H(u,M),\ell_H(v,M)\}\le\tau$. Graph collision with edge queries on $D_0\cup D_1$ has a dual adversary solution with $w_+(z')=\Oh(1)$ for every $z'\in D_1$ and $w_-(z)=\Oh(\eta^{2\alpha}+m_H(M))$ for every $z\in D_0$.
	\end{lemma}
	
	On a positive input, the degree bound need only hold for the endpoints of one marked edge $uv$ with $y_{uv}=1$. Section~\ref{subsec:high} handles triangles for which the small degree argument does not apply. To prove the lemma, we adapt the $\Oh(\eta^{92/139})$ algorithm of~\cite{CGKLPZ}. On a negative input to ordinary graph collision, a marked vertex has no marked neighbors. On an input in $D_0$, a marked vertex $u$ can have many marked neighbors $v$, provided that $y_{uv}=0$ for each of them. We use degree estimates to search for an edge satisfying the conditions for $D_1$. A second search handles the case in which we overestimate the marked degrees of both endpoints.
	
	We describe the searches first to explain which estimates we need and what properties the graph must have. Algorithm~\ref{alg:local} in Part 4 gives the steps in the order in which they are performed.
	
	\paragraph{Part 1: What the marked degree estimates must provide.}\label{par:local-searches}
	We first describe how to use the witness bounds of Section~\ref{subsec:composition-prelim} to decide whether a marked edge $uv$ with $y_{uv}=1$ remains after preprocessing. Let $H_{\mathrm{final}}$ denote the graph remaining after preprocessing. If necessary, we add vertices of degree zero to $H$ until it has $\eta$ vertices. All preprocessing steps retain this vertex set. The preprocessing data determine $H_{\mathrm{final}}$, and its maximum degree is at most $d$. Part 3 accounts for the edges removed from $H$ when constructing $H_{\mathrm{final}}$. Suppose the database contains a vector $\widehat\ell$ whose entry $\widehat\ell_u$ estimates the marked degree $\ell_{H_{\mathrm{final}}}(u,M)$ of $u$. Let $\mathcal E=\sum_u(\widehat\ell_u-\ell_{H_{\mathrm{final}}}(u,M))^2$ denote the total squared error. On an input in $D_1$, fix an edge satisfying the two conditions in Lemma~\ref{lem:local}. If this edge belongs to $H_{\mathrm{final}}$, both endpoints still have marked degree at most $\tau$, since deleting edges can only decrease marked degrees. We may assume $\tau\ge1$ for sufficiently large $\eta$. We first search vertices with small estimated degree, then account for the possibility that both endpoints have large estimates.
	
	Let $L=\{u\in V(H_{\mathrm{final}}):\widehat\ell_u\le 3\tau\}$. We first decide whether there is a marked edge $uv$ with $y_{uv}=1$ and at least one endpoint in $L$. For each $v$, let $g_v=x_v$ and let $N_{H_{\mathrm{final}}}(v)\cap L$ be its candidate list. Apply Lemma~\ref{lem:condition} with candidate predicate $x_u y_{uv}$. The lemma bounds the negative witness size of this search by
	\begin{equation}\label{eq:estimated-low}
		O\!\left(\eta+\sum_{u\in L}\ell_{H_{\mathrm{final}}}(u,M)\right) =O(\eta\tau+\sqrt{\eta\mathcal E}).
	\end{equation}
	For a marked $v$, we search $N_{H_{\mathrm{final}}}(v)\cap L$. Counting the same incidences from the other endpoint gives $\sum_{v:x_v=1}|N_{H_{\mathrm{final}}}(v)\cap L|=\sum_{u\in L}\ell_{H_{\mathrm{final}}}(u,M)$. For each $u\in L$, we have $\ell_{H_{\mathrm{final}}}(u,M)\le 3\tau+|\ell_{H_{\mathrm{final}}}(u,M)-\widehat\ell_u|$. By Cauchy--Schwarz, the sum of the absolute errors over $L$ is at most $\sqrt{\eta\mathcal E}$.
	
	Suppose both endpoints of the fixed edge lie outside $L$. Each has marked degree at most $\tau$ and estimated marked degree greater than $3\tau$. We would like to search only the vertices outside $L$ whose marked degrees are small. This restriction matters on negative inputs, since a large estimate may simply reflect a large marked degree.
	
	For this search it suffices to distinguish marked degrees at most $\tau$ from those greater than $2\tau$. To obtain a Boolean function defined on every input, we fix sampled positions in each neighbor list and count how many of the sampled positions contain a marked vertex.
	
	For $d>\tau$, pad the neighbor list of each $u$ to length $d$ with copies of an unmarked dummy vertex. Let $S_u$ be a sample of $\Theta((d/\tau)\log \eta)$ entries drawn uniformly with replacement from this list, independently for each $u$. Let
	\[
	\chi_u=\ind\!\left\{\sum_{j\in S_u}x_j \le\frac{3|S_u|\tau}{2d}\right\}.
	\]
	Each occurrence of $j$ in $S_u$ contributes $x_j$, including repeated occurrences. A uniformly sampled position contains a one with probability $\ell_{H_{\mathrm{final}}}(u,M)/d$. Thus the expected count is at most $|S_u|\tau/d$ for degree at most $\tau$ and greater than $2|S_u|\tau/d$ for degree greater than $2\tau$. Let $\kappa>0$ be any fixed constant. For a sufficiently large constant in the sample size, Chernoff bounds and a union bound give the following implications simultaneously for every $u$ with probability at least $1-\eta^{-\kappa}$
	\[
	\ell_{H_{\mathrm{final}}}(u,M)\le\tau\ \Longrightarrow\ \chi_u=1, \qquad \ell_{H_{\mathrm{final}}}(u,M)>2\tau\ \Longrightarrow\ \chi_u=0.
	\]
	For a fixed sample, the threshold is $\Theta(\log \eta)$. Searching for marked positions until the count exceeds the threshold, or until all have been found, computes $\chi_u$ with bounded error in $\Oh(\sqrt{d/\tau})$ queries by Lemma~\ref{lem:repeated-search}. For $d\le\tau$ every marked degree is at most $\tau$, so in this case let $\chi_u=1$ for every $u$.
	
	For each $u\notin L$, use $x_u\chi_u$ as the condition in Lemma~\ref{lem:condition} and search the full neighbor list of $u$ for a marked vertex $v$ with $y_{uv}=1$. Suppose the two implications above hold for every vertex. Each $u\notin L$ with $x_u\chi_u=1$ has marked degree at most $2\tau$ and estimated marked degree greater than $3\tau$. The error at $u$ is therefore greater than $\tau$. Each such vertex contributes at least $\tau^2$ to $\mathcal E$, so there are at most $\mathcal E/\tau^2$ such vertices. The negative witness size of this second search is $\Oh(\eta+\eta d/\tau+d\mathcal E/\tau^2)$. The first two terms bound the cost of evaluating the conditions at all vertices. The last term bounds the cost of searching the lists of length at most $d$ at vertices where the condition holds. If either of the two implications above fails at any vertex, the negative witness size is polynomially bounded, so its average contribution is negligible for sufficiently large $\kappa$. Even on this event, a pair $uv$ satisfies the search condition only if $x_ux_vy_{uv}=1$. For the fixed edge outside $L$, the marked degrees of both endpoints are at most $\tau$. Thus when both implications hold for every vertex, the condition $x_u\chi_u=1$ holds at each endpoint $u$ of the fixed edge. Conditioning the flow on this event increases the density by at most a constant factor.
	
	The cost in~\eqref{eq:estimated-low} depends on $\sqrt{\mathcal E}$, and the cost of the second search depends on $\mathcal E$. An upper bound on $\E\mathcal E$ controls both averages, since $\E\sqrt{\mathcal E}\le\sqrt{\E\mathcal E}$. We next construct estimates with such a bound.
	
	\paragraph{Part 2: Constructing the estimates.}
	Let $A$ be the adjacency matrix of $H_{\mathrm{final}}$ and let $\mathbf{x}=(x_v)_{v\in V(H_{\mathrm{final}})}$. The vector of true marked degrees is $A\mathbf{x}$. We will estimate it by $A\mathbf{x}'$ for a binary vector $\mathbf{x}'$ chosen from the sampled data. Expanding the squared error gives
	\[
	\|A\mathbf{x}'-A\mathbf{x}\|^2 =\|A\mathbf{x}'\|^2-2\langle \mathbf{x}',A^2\mathbf{x}\rangle+\|A\mathbf{x}\|^2.
	\]
	The last term is independent of $\mathbf{x}'$, and the graph determines $\|A\mathbf{x}'\|^2$. Let $g=A^2\mathbf{x}$. An estimate of $g$ suffices to choose $\mathbf{x}'$. The entries of $A^2$ are common neighbor counts in the known graph $H_{\mathrm{final}}$.
	
	After constructing $H_{\mathrm{final}}$, let $w_1,\ldots,w_s$ be independent uniform vertices of $H_{\mathrm{final}}$. Query $x_{w_1},\ldots,x_{w_s}$ and let
	\[
	c_{vw}=(A^2)_{vw}=|N_{H_{\mathrm{final}}}(v)\cap N_{H_{\mathrm{final}}}(w)|,\qquad \widehat g_v=\frac{\eta}{s}\sum_{i=1}^s c_{v w_i}x_{w_i}.
	\]
	The vector $\widehat g$ is an unbiased estimate of $g$. Let $\mathbf{x}'$ be the first minimizer of $\|A\mathbf{x}'\|^2-2\langle \mathbf{x}',\widehat g\rangle$ over $\{0,1\}^{\eta}$ in the fixed order, and let $\widehat\ell=A\mathbf{x}'$ denote the estimated degree vector. All common neighbor counts and the minimization are computed from the known graph and the values $x_{w_i}$, so they require no further queries.
	
	Since $\mathbf{x}$ is binary, it is among the vectors over which we minimize. Comparing the objective at $\mathbf{x}'$ and $\mathbf{x}$ and rearranging gives, as in~\cite[Lemma~3.3]{CGKLPZ},
	\begin{equation}\label{eq:comparison}
		\mathcal E=\|A\mathbf{x}'-A\mathbf{x}\|^2 \le2\langle \mathbf{x}'-\mathbf{x},\widehat g-g\rangle \le2\sqrt{\eta}\,\|\widehat g-g\|.
	\end{equation}
	The last inequality uses $\|\mathbf{x}'-\mathbf{x}\|\le\sqrt{\eta}$, since both vectors are binary.
	
	To bound the variance of $\widehat g$, we need an upper bound on $\sum_{w\in M}\sum_v c_{vw}^2$. This sum counts closed walks of length four in $H_{\mathrm{final}}$ starting at a marked vertex. Indeed, $c_{vw}^2$ counts ordered pairs of walks of length two from $w$ to $v$. Traversing the first walk and then the second in reverse gives a closed walk with first vertex $w$ and middle vertex $v$. We will arrange that, for a parameter $h\ge1$,
	\begin{equation}\label{eq:four-walk-bound}
		\sum_{w\in M}\sum_v c_{vw}^2\le h\vol_{H_{\mathrm{final}}}(M).
	\end{equation}
	Conditional on $H_{\mathrm{final}}$, the vector $\widehat g$ is the mean of $s$ independent copies of $\eta x_w(c_{vw})_v$ for a uniform vertex $w$. Each copy has expectation $g$. Subtracting the squared norm of its mean from its second moment gives
	\[
	\E[\|\widehat g-g\|^2\mid H_{\mathrm{final}}] =\frac{1}{s}\left(\eta\sum_{w\in M}\sum_v c_{vw}^2-\|g\|^2\right) \le\frac{\eta h}{s}\vol_{H_{\mathrm{final}}}(M).
	\]
	If earlier preprocessing also gives $\E\vol_{H_{\mathrm{final}}}(M)=O(\eta^2/s)$, then~\eqref{eq:comparison} and Jensen's inequality imply $\E[\mathcal E]=O(\eta^2\sqrt h/s)$. The estimation samples are independent of the samples that produced $H_{\mathrm{final}}$. We can therefore bound the variance for each fixed $H_{\mathrm{final}}$ and then average over $H_{\mathrm{final}}$. This is why an expectation bound on $\vol_{H_{\mathrm{final}}}(M)$ suffices.
	
	\paragraph{Part 3: Constructing the graph for the two searches.}\label{par:local-preprocess}
	We now construct a graph $H_{\mathrm{final}}$ with the marked volume and closed walk bounds needed in Part 2. We first use neighborhood sampling to reduce the marked volume while retaining the fixed edge with high probability. We then partition the surviving edges between $H_{\mathrm{final}}$ and the subgraphs searched separately. Since these edge sets are disjoint, the sum of their marked edge counts is at most $m_H(M)$.
	
	Sample $s$ vertices of the padded graph $H$ independently and uniformly, and query $x_v$ for each sampled vertex $v$. Delete all edges incident to a neighbor of a sampled marked vertex. By Lemma~\ref{lem:sample-delete}, the resulting graph $H_{\mathrm{rem}}$ has expected marked volume $O(\eta^2/s)$. Each endpoint of the fixed edge has at most $\tau$ marked neighbors in $H$, so the probability of deleting this edge is at most $2s\tau/\eta$. This tends to zero at our choice of parameters. The sampled marked vertices determine $H_{\mathrm{rem}}$.
	
	We next search the edges incident to vertices of ordinary degree greater than $d$. After we remove these edges, the remaining graph has maximum degree at most $d$. A vertex with ordinary degree greater than $d$ contributes more than $d$ to the volume if marked. There are therefore at most $\vol_{H_{\mathrm{rem}}}(M)/d$ marked vertices among those of ordinary degree greater than $d$ in $H_{\mathrm{rem}}$. The following search procedure uses a bound on the number of marked vertices on one side.
	
	\begin{lemma}[Graph collision by sampling vertices from one part]\label{lem:cover}
		Let $H$ be a known bipartite graph with at most $\eta$ vertices, and let $1\le r\le\eta/2$ be an integer. On the full input domain, graph collision with edge queries has a dual adversary solution with positive witness size $\Oh(1)$ and negative witness size $w_-(z)=\Oh(r^2 k/\eta+\eta^2/r+m_H(M))$, where $M$ is the set of marked vertices on $z$ and $k$ is the number of left vertices in $M$. For $r=\Theta(\eta^{2/3})$, the negative witness size is $\Oh(\eta^{4/3}+m_H(M))$.
	\end{lemma}
	\begin{proof}
		Add unmarked vertices of degree zero to the left part until it has size $\eta$. Choose a uniformly random subset of size $r-1$ from the left part and load the marked positions in this subset. Averaging the bound of Lemma~\ref{lem:sparse} over this subset gives negative witness size $\Oh(r+r^2k/\eta)$. On a positive input, fix a marked edge $uv$ with $y_{uv}=1$. Inserting $u$ requires one query to $x_u$. By Lemma~\ref{lem:insert-subset}, the initial density is $O(1)$, the insertion density is $\eta$, and the completed subset $R$ has density $\eta/r$. The database now contains $R$ and the vector $(x_u)_{u\in R}$ in a fixed order.
		
		Apply Lemma~\ref{lem:condition} with $x_v$ as the condition for each right vertex $v$, its known marked neighbors in $R$ as its candidate list, and $y_{uv}$ as the candidate predicate for $u$. Thus an edge $uv$ satisfies the search condition exactly when $u\in R$ and $x_ux_vy_{uv}=1$. Let $V$ denote the right part of $H$. Then $m_{H[R,V]}(M)$ counts the marked edges of $H$ whose left endpoint belongs to $R$. The negative witness size before applying the density factor is $O(\eta+m_{H[R,V]}(M))$. Each left endpoint belongs to a uniform $R$ with probability $r/\eta$, so $\E_R m_{H[R,V]}(M)=(r/\eta)m_H(M)$. Multiplying the average negative witness size by the density $\eta/r$ gives $O(\eta^2/r+m_H(M))$.
		
		The initial loading contributes $\Oh(r+r^2k/\eta)$ to the negative witness size, and insertion contributes $O(\eta)$. The terms $r$ and $\eta$ are absorbed by $\eta^2/r$, leaving the claimed bound. For $r=\Theta(\eta^{2/3})$, the bound follows from $k\le\eta$.
	\end{proof}
	
	To apply this lemma to the edges of $H_{\mathrm{rem}}$ incident to a known set $S$, orient each such edge from an endpoint in $S$, breaking ties in a fixed order. Use a left copy of the tails and a right copy of the heads. Each vertex of $H_{\mathrm{rem}}$ has at most two copies, so we apply Lemma~\ref{lem:cover} with vertex bound $2\eta$. A query to either copy of a vertex $v$ is a query to $x_v$. Each edge occurs once, and every marked left vertex comes from $S$.
	
	Let $S=\{u\in V(H_{\mathrm{rem}}):\deg_{H_{\mathrm{rem}}}(u)>d\}$. Let $H_{\mathrm{high}}$ be the spanning subgraph of $H_{\mathrm{rem}}$ consisting of all edges with at least one endpoint in $S$. For each sample, let $k$ denote the number of marked left vertices in Lemma~\ref{lem:cover}. Since $k\le |S\cap M|\le \vol_{H_{\mathrm{rem}}}(M)/d$, we have $\E[k]=O(\eta^2/(sd))$. The expected contribution of $r^2k/\eta$ is therefore $O(r^2\eta/(sd))$. This term and $\eta^2/r$ balance at $r\asymp(\eta sd)^{1/3}$. Let $r$ be the smaller of $\lfloor(\eta sd)^{1/3}\rfloor$ and $\lfloor \eta/2\rfloor$. The expected negative witness size is
	\begin{equation}\label{eq:high-local}
		\Oh\!\left(\eta+\frac{\eta^{5/3}}{(sd)^{1/3}}+\E m_{H_{\mathrm{high}}}(M)\right).
	\end{equation}
	Let $H_0$ denote the graph obtained by deleting the edges of $H_{\mathrm{high}}$ from $H_{\mathrm{rem}}$. Its maximum degree is at most $d$, and deleting edges can only decrease the marked volume.
	
	To obtain~\eqref{eq:four-walk-bound}, let $H_i$ denote the graph after $i$ iterations of the following procedure, starting from $H_0$. In $H_i$, look for an edge $uv$ with at least $h$ edges between $N_{H_i}(u)$ and $N_{H_i}(v)$. These two neighborhoods lie in opposite parts. If no such edge exists, stop and let $H_{\mathrm{final}}=H_i$. Otherwise choose the first such edge in the fixed order and store the subgraph $H_i[N_{H_i}(u),N_{H_i}(v)]$. Let $H_{i+1}$ denote the graph obtained from $H_i$ by deleting the edges of this subgraph and retaining all vertices (Figure~\ref{fig:four-walks}(a)).
	
	\begingroup
	\setlength{\intextsep}{7pt}
	\begin{figure}[!htbp]
		\centering
		\begin{tikzpicture}[figbase]
			\begin{scope}
				\foreach \n/\y in {p1/2.4,u/1.6,p2/0.8,p3/0.0} \coordinate (a\n) at (0,\y);
				\foreach \n/\y in {q1/2.4,v/1.6,q2/0.8,q3/0.0} \coordinate (a\n) at (3.0,\y);
				\draw[region] (-0.28,0.55) rectangle (0.28,2.65);
				\draw[region] (2.72,0.55) rectangle (3.28,2.65);
				\node at (0,3.0) {$N_{H_i}(v)$};
				\node at (3.0,3.0) {$N_{H_i}(u)$};
				\foreach \a/\b in {p3/q1,p2/q3,p3/q3} \draw[hedge] (a\a) -- (a\b);
				\foreach \a/\b in {u/q1,u/q2,p1/v,p2/v,p1/q1,p2/q2,p1/q2}
				\draw[draw=black, line width=0.75pt] (a\a) -- (a\b);
				\draw[draw=black, line width=1.6pt] (au) -- (av);
				\foreach \n in {p1,u,p2,p3,q1,v,q2,q3} \node[vtx] at (a\n) {};
				\node[anchor=east] at (-0.34,1.6) {$u$};
				\node[anchor=west] at (3.34,1.6) {$v$};
				\node[below=4pt] at (ap3) {$U$};
				\node[below=4pt] at (aq3) {$V$};
				\node at (1.5,-0.95) {(a)};
			\end{scope}
			\begin{scope}[xshift=6.4cm]
				\foreach \n/\y in {w/2.4,v/1.6,p/0.8,pp/0.0} \coordinate (b\n) at (0,\y);
				\foreach \n/\y in {u/2.4,t/1.6,q/0.8,qq/0.0} \coordinate (b\n) at (3.0,\y);
				\draw[region] (-0.28,0.55) rectangle (0.28,2.65);
				\draw[region] (2.72,0.55) rectangle (3.28,2.65);
				\node at (0,3.0) {$N(u)$};
				\node at (3.0,3.0) {$N(w)$};
				\foreach \a/\b in {pp/t,v/qq,w/q,p/u,p/q} \draw[hedge] (b\a) -- (b\b);
				\draw[draw=black, line width=0.8pt, midarrow] (bw) -- (bu);
				\draw[draw=black, line width=0.8pt, midarrow=0.3] (bu) -- (bv);
				\draw[draw=black, line width=1.6pt, midarrow] (bv) -- (bt);
				\draw[draw=black, line width=0.8pt, midarrow=0.3] (bt) -- (bw);
				\node[mvtx] at (bw) {};
				\foreach \n in {v,p,pp,u,t,q,qq} \node[vtx] at (b\n) {};
				\node[anchor=east] at (-0.34,2.4) {$w$};
				\node[anchor=east] at (-0.34,1.6) {$v$};
				\node[anchor=west] at (3.34,2.4) {$u$};
				\node[anchor=west] at (3.34,1.6) {$t$};
				\node[below=4pt] at (bpp) {$U$};
				\node[below=4pt] at (bqq) {$V$};
				\node at (1.5,-0.95) {(b)};
			\end{scope}
		\end{tikzpicture}
		\caption{\small Two examples with $h=8$. (a) The eight black edges join $N_{H_i}(v)$ to $N_{H_i}(u)$. We search this subgraph and delete its edges, leaving the gray edges. (b) In $H_{\mathrm{final}}$, only seven edges join $N(u)$ to $N(w)$. Each determines one closed walk of length four starting with $wu$, so there are fewer than $h$ such walks. The bold edge $vt$ gives $(w,u,v,t,w)$.}\label{fig:four-walks}
	\end{figure}
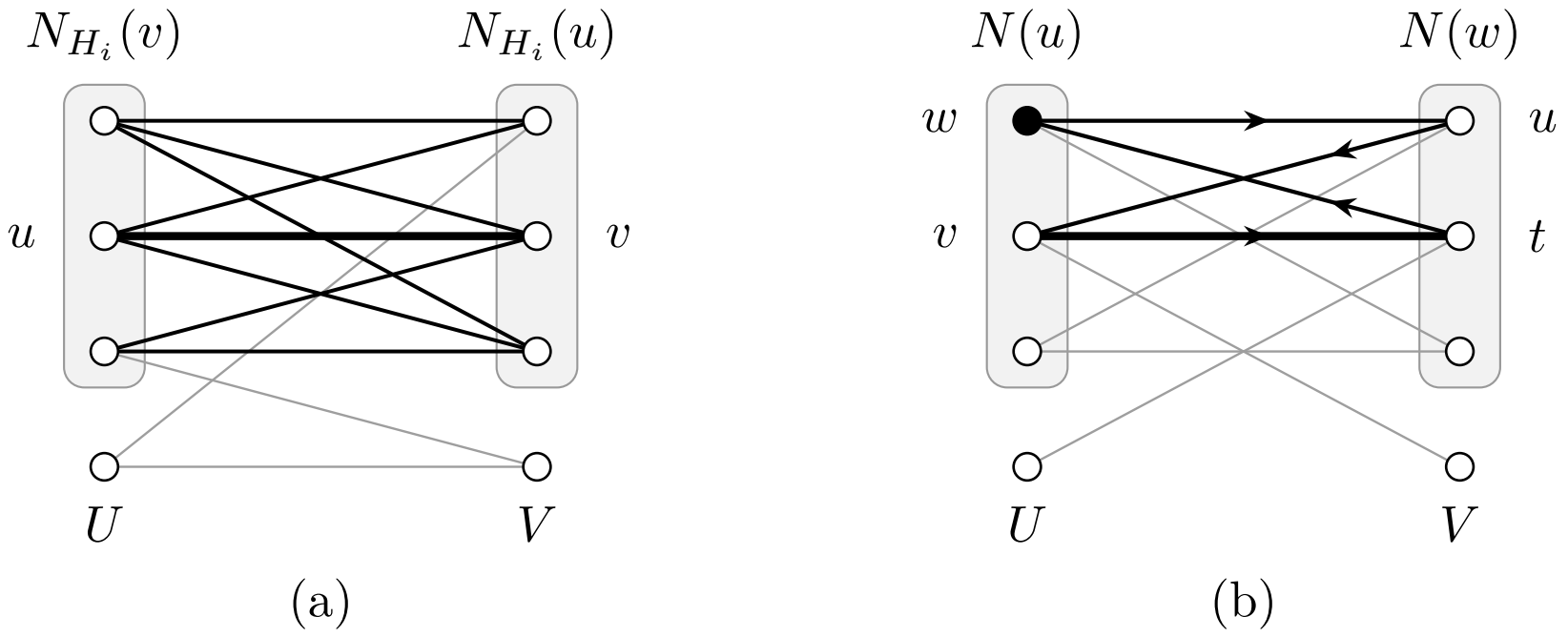
	\endgroup
	
	Each step removes at least $h$ of the $O(\eta d)$ edges in $H_0$, so there are $O(\eta d/h)$ steps. Each stored subgraph has at most $2d$ vertices. Apply the unrestricted bound of Lemma~\ref{lem:cover} to each stored subgraph and take the OR of their answers. For each step $i$, let $\Delta_i=m_{H_i}(M)-m_{H_{i+1}}(M)$ denote the number of marked edges removed at that step. Summing the negative witness sizes over these steps gives $\Oh(\eta d^{7/3}/h+\sum_i\Delta_i)$.
	
	\Needspace{6\baselineskip}
	To count the closed walks as in~\cite[Section~3, Part~4]{CGKLPZ}, fix their first directed edge $wu$, with $w$ marked. The possible continuations $(w,u,v,t,w)$ correspond exactly to the edges $vt$ between the neighborhoods of $u$ and $w$ in $H_{\mathrm{final}}$, including the choices $v=w$ or $t=u$. Since the neighborhoods lie in opposite parts, the edge $vt$ determines the order of $v,t$ uniquely. Thus the stopping rule leaves fewer than $h$ continuations for each $wu$ (Figure~\ref{fig:four-walks}(b)). Summing over the $\vol_{H_{\mathrm{final}}}(M)$ choices of $wu$ proves~\eqref{eq:four-walk-bound}. The edge sets of $H_{\mathrm{high}}$ and the selected subgraphs are pairwise disjoint. Consequently, $m_{H_{\mathrm{high}}}(M)+\sum_i \Delta_i\le m_H(M)$.
	
	\paragraph{Part 4: Combining the collision searches.}
	Parts 1 and 2 identify the properties of $H_{\mathrm{final}}$ needed by the two searches. Algorithm~\ref{alg:local} gives the updates in the order they are performed, starting with the deletions from Part 3.
	
	\begin{algorithm}[H]
		\caption{Graph collision with edge queries}\label{alg:local}
		\small
		\textbf{Input:} A known bipartite graph $H$, query access to $x_v$ for $v\in V(H)$ and $y_{uv}$ for $uv\in E(H)$, and the parameters $s,d,h,\tau$.\\
		\textbf{Output:} A graph composition instance for the problem on $D_0\cup D_1$ in Lemma~\ref{lem:local}.
		\begin{steps}
			\item Sample $s$ vertices uniformly with replacement and query $x_{v_i}$ for each sampled vertex $v_i$. Delete every edge incident to $N_{\mathrm{samp}}$, the union of the neighborhoods of the sampled marked vertices.
			\item Use the search procedure of Lemma~\ref{lem:cover} for edges incident to vertices of ordinary degree greater than $d$, with its sample size chosen as in Part 3. Let $H_0$ denote the graph obtained by deleting those edges.
			\item In $H_i$, choose the first edge $uv$ with at least $h$ edges between its two neighborhoods. Use the search procedure of Lemma~\ref{lem:cover} on the subgraph between them. Delete its edges to obtain $H_{i+1}$ and repeat. When no such edge exists, let $H_{\mathrm{final}}=H_i$.
			\item Independently of the earlier sample, draw $w_1,\ldots,w_s$ uniformly with replacement from $V(H_{\mathrm{final}})$. Query $x_{w_1},\ldots,x_{w_s}$ and compute $\widehat g$, $\mathbf{x}'$, and $\widehat\ell$.
			\item Search for a marked edge $uv$ with $y_{uv}=1$ and at least one endpoint in $L$. Also search the neighbors of marked vertices $u\notin L$ with $\chi_u=1$, as in Part 1.
			\item Compose the database updates and the OR of the collision searches using Lemma~\ref{lem:load}.
		\end{steps}
	\end{algorithm}
	
	\begin{proof}[Proof of Lemma~\ref{lem:local}]
		Fix a marked edge $uv$ with $y_{uv}=1$ and $\max\{\ell_H(u,M),\ell_H(v,M)\}\le\tau$. Condition the flow on the fixed edge remaining after the first deletion step. If a later step removes it, use the positive witness for the search on the subgraph containing it. Otherwise the edge belongs to $H_{\mathrm{final}}$. If it has an endpoint in $L$, use the first search from Part 1. If both endpoints are outside $L$, condition on both implications for $\chi_u$ holding at every vertex. The second search then includes the fixed edge. For the parameters chosen below, each event on which we condition has probability bounded below by a positive constant.
		
		Every search requires a pair $uv$ satisfying $x_ux_vy_{uv}=1$. Thus every input in $D_0$ belongs to the negative domain of each search, even when $m_H(M)>0$. When two inputs give the same stored database, they specify the same graphs after deletion and the same candidate lists. Each predicate $\chi_u$ is a deterministic function of the input once its sampling choices are fixed. Thus Lemmas~\ref{lem:loading} and~\ref{lem:load} apply to the search used by the flow for the fixed edge.
		
		The two samples of vertices in Steps 1 and 4 of Algorithm~\ref{alg:local} contribute $O(s^2)$ to the negative witness size. \hyperref[par:local-searches]{Part 1} bounds the costs of the two searches in $H_{\mathrm{final}}$ in Step 5. Equation~\eqref{eq:high-local} bounds the cost of searching edges incident to vertices of degree greater than $d$ in Step 2. The cost of searching the subgraphs selected in Step 3 is the sum obtained in \hyperref[par:local-preprocess]{Part 3}. We average these bounds, use $\E[\sqrt{\mathcal E}]\le\sqrt{\E[\mathcal E]}$, and substitute $\E[\mathcal E]=O(\eta^2\sqrt h/s)$ from Part 2. The resulting contributions to the negative witness size, apart from the marked edge counts and lower order terms, are
		\begin{equation}\label{eq:local-charges}
			\underbrace{s^2}_{\text{Sampling}}+ \underbrace{\frac{\eta^{5/3}}{(sd)^{1/3}}+\frac{\eta d^{7/3}}h}_{\text{Searches outside }H_{\mathrm{final}}}+ \underbrace{\eta\tau+\frac{\eta^{3/2}h^{1/4}}{\sqrt s}}_{\text{Small estimates}}+ \underbrace{\frac{\eta d}{\tau}+\frac{d\eta^2\sqrt h}{s\tau^2}}_{\text{Overestimated degrees}}.
		\end{equation}
		
		The omitted $\eta$ term is smaller at the chosen parameters. The marked edge contributions add to $\Oh(m_H(M))$, and the remaining sample dependent negative witness sizes are averaged by Lemma~\ref{lem:load}.
		
		Let
		\begin{equation}\label{eq:local-parameters}
			s=\eta^{92/139},\quad d=\eta^{51/139},\quad h=\eta^{74/139},\quad \tau=c_0\eta^{45/139}.
		\end{equation}
		In powers of $\eta^{1/139}$, the seven terms in~\eqref{eq:local-charges} have exponents $184$, $184$, $184$, $184$, $181$, $145$, and $184$, respectively. Also $s\tau/\eta=O(\eta^{-2/139})$, so the first deletion retains the fixed edge with probability tending to one. The probability that all predicates $\chi_u$ satisfy the two implications in Part 1 also tends to one. Lemma~\ref{lem:load} now gives the claimed witness sizes.
	\end{proof}
	
	To see that the exponent is optimal for~\eqref{eq:local-charges}, suppose that $\eta>1$ and each term is at most $\eta^{2\alpha}$. The terms $s^2$ and $\eta\tau$ give $s\le\eta^\alpha$ and $\tau\le\eta^{2\alpha-1}$. The two terms for the searches outside $H_{\mathrm{final}}$ give $sd\ge\eta^{5-6\alpha}$ and $h\ge\eta^{1-2\alpha}d^{7/3}$. In particular, $d\ge\eta^{5-7\alpha}$. To obtain an upper bound on $d$, combine the lower bound on $h$ with the last term of~\eqref{eq:local-charges} to get
	\[
	\eta^{1/2-\alpha}d^{13/6}\le d\sqrt h\le s\tau^2\eta^{2\alpha-2}\le\eta^{7\alpha-4}.
	\]
	Thus $\eta^{5-7\alpha}\le d\le\eta^{(48\alpha-27)/13}$, which implies $\alpha\ge92/139$. The parameters in~\eqref{eq:local-parameters} attain this exponent.
	
	\subsection{Listing all marked edges}\label{subsec:listing}
	
	In Section~\ref{subsec:high}, the left endpoints of the marked edges determine which vertices to consider in the final search. We also need to identify the marked right vertices that have a marked neighbor in a given subset of the left part. The list of marked edges determines both sets. Here the bipartite graph $H$ is known and a query to $x_v$ reveals whether $v$ is marked.
	
	Jeffery, Kothari, and Magniez~\cite[arXiv version, Section~3.3]{JKM12} previously considered the problem of listing all marked edges in the context of Boolean matrix multiplication. Their query bound also depends on the number of nonedges of $H$. Here we obtain a bound that depends only on the number of vertices and the number of marked edges.
	
	\begin{lemma}[Listing all marked edges]\label{lem:list-edges}
		Let $H$ be a known bipartite graph with at most $\eta$ vertices. For every integer $1\le s\le\eta$, there is a database update that stores $E(H[M])$ in a fixed order with positive witness size $\Oh(1)$ on every input. For every integer $k\ge1$, the same update has negative witness size $\Oh(s^2+k\eta^2/s)$ on every input with at most $k$ marked edges. The same bounds hold for an update that stores only the set of left endpoints of marked edges.
	\end{lemma}
	\begin{proof}
		\par\medskip\noindent\textbf{Edges incident to neighbors of sampled marked vertices.}
		If $H$ has no vertices, the output is the empty list. Otherwise sample $s$ vertices independently and uniformly with replacement, and load $x_v$ for each sampled vertex $v$. This costs positive witness size $O(1)$ and negative witness size $O(s^2)$ by Lemma~\ref{lem:loading}. As in Lemma~\ref{lem:sample-delete}, let $N_{\mathrm{samp}}$ be the union of the neighborhoods of the sampled marked vertices. First load $(x_v)_{v\in N_{\mathrm{samp}}}$ to identify $N_{\mathrm{samp}}\cap M$. Load $x_v$ also for every $v\in\bigcup_{u\in N_{\mathrm{samp}}\cap M}N_H(u)$.
		
		Each marked vertex in $N_{\mathrm{samp}}$ is adjacent to a sampled marked vertex. Each marked vertex found in the second set is adjacent to a vertex of $N_{\mathrm{samp}}\cap M$. Each one in either string therefore corresponds to an endpoint of a marked edge. There are at most $k$ marked edges, hence at most $2k$ such endpoints, and each vertex occurs at most once in each string. Thus each string has length at most $\eta$ and contains at most $2k$ ones. By Lemma~\ref{lem:sparse} their combined positive witness size is $\Oh(1)$ and their negative witness size is $\Oh(\eta k)$. The two strings determine all marked edges incident to $N_{\mathrm{samp}}$.
		
		\par\medskip\noindent\textbf{Edges remaining after deletion.}
		Let $H_{\mathrm{rem}}$ denote the known graph obtained from $H$ by deleting all edges incident to $N_{\mathrm{samp}}$. For each $u\in V(H_{\mathrm{rem}})$, let $f_u=x_u\ind\{\exists v\in N_{H_{\mathrm{rem}}}(u):x_v=1\}$. The remaining marked edges are exactly $\{uv\in E(H_{\mathrm{rem}}):f_u=f_v=1\}$, and at most $2k$ vertices $u$ satisfy $f_u=1$. By Lemma~\ref{lem:condition}, the decision problem for $f_u$ has positive witness size $O(1)$ and, when $f_u=0$, negative witness size $O(1+x_u\deg_{H_{\mathrm{rem}}}(u))$. After a constant rescaling the positive bound is one. Summing the negative bounds over the zeros gives $B=O(\eta+\vol_{H_{\mathrm{rem}}}(M))$ in Lemma~\ref{lem:bit-vector}.
		
		Let $\lambda=\eta^2/s$ in that lemma. For each fixed input, Lemma~\ref{lem:sample-delete} with $|V(H)|\le\eta$ gives $\E\vol_{H_{\mathrm{rem}}}(M)=O(\eta^2/s)$ over the initial sample. Since $s\le \eta$, we have $\E B=O(\lambda)$ on every input. Thus the expected positive witness size of loading $(f_u)_u$ is $\Oh(1)$, and the expected negative witness size is $\Oh(k\eta^2/s)$.
		
		For each fixed sample, copy the marked edges in the fixed order and then reverse the updates to erase the intermediate data. To retain only the left endpoints, copy that set instead. The final output is the same for every sample. For each pair of inputs, the witnesses for every sample therefore satisfy~\eqref{eq:update-factor} with the same right hand side, the indicator that the two outputs differ. Take the direct sum over samples, multiplying each sample's negative and positive witnesses by the square root of its probability. The inner products still sum to the same indicator, and both witness sizes equal their respective averages. Adding the initial loading costs gives the stated bound.
	\end{proof}
	
	The number of marked edges in Section~\ref{subsec:high} depends on the center $w$. We have a bound on the average over $w$, but we do not know the number for any particular center. We combine the updates of Lemma~\ref{lem:list-edges} for different sample sizes to obtain a single update whose witness bound depends on the actual number of marked edges.
	
	\begin{corollary}[Listing without knowing the number of marked edges]\label{cor:listing}
		Let $H$ be a known bipartite graph on at most $\eta$ vertices, where $\eta\ge1$. For each input $z$, let $k_z=\max\{1,m_H(M)\}$. There is a single database update that stores $E(H[M])$ in a fixed order and has witness sizes
		\[
		w_+(z)=\Oh(1),\qquad w_-(z)=\Oh\!\left(\min\{\eta^2,\eta^{4/3}k_z^{2/3}\}\right).
		\]
	\end{corollary}
	\begin{proof}
		For $1\le s\le\eta$, let $\psi^s,\phi^s$ denote the negative and positive witnesses from Lemma~\ref{lem:list-edges} for sample size $s$, suppressing the query index. Let $\psi^*,\phi^*$ denote the witnesses for querying $x_v$ for every $v\in V(H)$ and computing the same list. By Lemma~\ref{lem:loading}, their sizes are $O(\eta^2)$ and $O(1)$, respectively.
		
		For the positive witness, take the direct sum of $\phi^*$ and the vectors $\phi^s/\sqrt{s}$ for $1\le s\le\eta$. Its size is $\Oh(1)$ since $\sum_{s=1}^{\eta}1/s=O(\log\eta)$. Only the choice of the negative witness depends on $k_z$.
		
		If $k_z>\eta$, use $\psi^*$ alone, with all other components zero. Then only the pair $\psi^*,\phi^*$ contributes to~\eqref{eq:update-factor}, and the negative witness size is $O(\eta^2)$. Otherwise, let $t=\lceil(\eta^2k_z)^{1/3}\rceil\le\eta$. Use $\sqrt{s}\,\psi^s/t$ for $1\le s\le t$ and zero in every other component. All sample sizes give the same output. Thus for every $z'$, each of these $t$ components contributes $1/t$ times the right hand side of~\eqref{eq:update-factor}. By Lemma~\ref{lem:list-edges}, the negative witness size is
		\[
		\Oh\!\left(\frac{1}{t^2}\sum_{s=1}^t s\left(s^2+\frac{k_z\eta^2}{s}\right)\right)
		=\Oh\!\left(t^2+\frac{k_z\eta^2}{t}\right)=\Oh\!\left(\eta^{4/3}k_z^{2/3}\right).
		\]
	\end{proof}
	
	On the promise of at most $k$ marked edges, where $k\ge1$, the function evaluation bound gives a bounded error algorithm that lists them using $\Oh(\min\{\eta,\eta^{2/3}k^{1/3}\})$ queries.
	
	\section{Triangle finding}\label{sec:triangle}
	
	We now use the two graph collision algorithms from Section~\ref{sec:local-proofs} to prove our main result.
	
	\begin{restatedmain}
		There is a quantum algorithm for triangle finding on simple undirected graphs with $n$ vertices that succeeds with probability at least $2/3$ on every input and uses $\Oh(n^{5/4-\delta})$ queries to the adjacency matrix, where $\delta=1/7328$.
	\end{restatedmain}
	
	After preprocessing (Section~\ref{subsec:preprocess}), we search for triangles whose two base vertices have small marked degree (Section~\ref{subsec:low}) and for triangles with a base vertex of large marked degree (Section~\ref{subsec:high}). In Section~\ref{sec:balance}, we combine the two searches and optimize the parameters.
	
	\subsection{Preprocessing}\label{subsec:preprocess}
	
	Following Le Gall~\cite{LG}, let $X$ be a uniformly random subset of $W$ of size $x$. In Lemma~\ref{lem:sample-centers}, we bound the number of common neighbors in $W$ of a pair $u,v$ with no common neighbor in $X$. In Lemma~\ref{lem:average-pairs}, we use this bound to estimate the average number of marked edges over all centers.
	
	\begin{definition}[Pairs with no sampled common neighbor]\label{def:pair-graph}
		Let $S\subseteq W$. Let the \emph{candidate pairs for $S$} be the pairs $(u,v)\in U\times V$ satisfying $N_G(u)\cap N_G(v)\cap S=\varnothing$. Let $H_S$ denote the bipartite graph with parts $U,V$ and edge set consisting of the candidate pairs for $S$.
	\end{definition}
	
	For each $(u,v)\in U\times V$, we have $H_S(u,v)=\prod_{w\in S}(1-G(w,u)G(w,v))$.
	The rows $G(u,S)$ and $G(v,S)$ therefore determine whether $(u,v)$ is a candidate pair for $S$ without a query to $G(u,v)$.
	
	\begin{lemma}[Sampling centers]\label{lem:sample-centers}
		Let $1\le x\le n$ and let $X$ be uniform in $\binom{W}{x}$. With probability at least $1-n^{-3}$ over $X$,
		\begin{equation}\label{eq:sample-X}
			H_X(u,v)=1\quad\Longrightarrow\quad \sum_{w\in W}G(w,u)G(w,v)=O\!\left(\frac{n\log n}{x}\right)
		\end{equation}
		simultaneously for all $u\in U,v\in V$.
	\end{lemma}
	\begin{proof}
		Fix a base pair with $k$ common neighbors in $W$. The probability that $X$ misses all of them is at most $(1-k/n)^x\le e^{-kx/n}\le 2^{-kx/n}$. If $k>5n\log n/x$, this probability is at most $n^{-5}$. A union bound over the $n^2$ base pairs proves~\eqref{eq:sample-X}.
	\end{proof}
	
	For every sample size, we use the absolute constant from this proof in the sampling condition~\eqref{eq:sample-X}.
	
	Recall from Section~\ref{subsec:triangle-prelim} that $M_w=\{i\in U\cup V:G(w,i)=1\}$. For any bipartite graph $H$ between subsets of $U$ and $V$, the number of marked edges is $m_H(M_w)=\sum_{uv\in E(H)}G(w,u)G(w,v)$. Each such edge contributes one even if $G(u,v)=0$.
	
	For a pair in $H_X$, dividing~\eqref{eq:sample-X} by $n$ bounds the probability that both endpoints are adjacent to a uniformly chosen center $w$. Summing these probabilities gives the expected number of marked edges in any fixed set of candidate pairs. We state the calculation for a general sample $S$, since we will also use it with a smaller set of centers.
	
	\begin{lemma}[Averaging over the center]\label{lem:average-pairs}
		Let $S\subseteq W$ be nonempty and suppose that
		\[
		H_S(u,v)=1\quad\Longrightarrow\quad \sum_{w\in W}G(w,u)G(w,v)=O\!\left(\frac{n\log n}{|S|}\right)
		\]
		for all $u\in U$ and $v\in V$. Let $A\subseteq U$ and $C\subseteq V$ be fixed. For a uniform $w\in W$, we have $\mathbb E_w m_{H_S[A,C]}(M_w)=O(|A||C|\log n/|S|)$.
	\end{lemma}
	\begin{proof}
		Expanding $m_{H_S[A,C]}(M_w)$ and exchanging the two sums gives
		\[
		\E_w m_{H_S[A,C]}(M_w)=\frac1n\sum_{u\in A,v\in C}H_S(u,v) \sum_{w\in W}G(w,u)G(w,v).
		\]
		For each of the at most $|A||C|$ candidate pairs, the inner sum is $O(n\log n/|S|)$.
	\end{proof}
	
	For each fixed input, the probability that $X$ fails~\eqref{eq:sample-X} is $O(n^{-3})$. We include this probability in the final error bound and analyze the two decision algorithms on triangle-free inputs satisfying~\eqref{eq:sample-X}. The query bounds hold for every choice of $X$, and neither algorithm needs to check whether~\eqref{eq:sample-X} holds.
	
	We now classify the triangles $(w,u,v)$ with $uv\in E(H_X)$ according to the marked degrees of their base vertices. For each $i\in U\cup V$, the marked degree of $i$ for center $w$ is $\ell_{H_X}(i,M_w)=|N_{H_X}(i)\cap M_w|$.
	Let $y\le x$ be a sample size to be chosen later. If $\max\{\ell_{H_X}(u,M_w),\ell_{H_X}(v,M_w)\}\le n/y$, we choose the sample sizes so that, conditional on sampling both $u$ and $v$, their marked degrees in the sampled subgraph satisfy the bound in Lemma~\ref{lem:local} with constant probability. If one degree exceeds $n/y$, a uniform sample of $y$ vertices from the opposite part meets that marked neighborhood with constant probability. We run the decision algorithm for large marked degree once with $U$ as the left part and once with $V$ as the left part, so that either endpoint can play this role.
	
	\subsection{Triangles with two vertices of small marked degree}\label{subsec:low}
	
	Let $a$ denote the number of vertices sampled from each of $U$ and $V$. For every sampled vertex $i$, query $G(i,w)$ for each $w\in X$ to determine its neighbors in $X$. We use these neighborhoods in two searches. Among sampled pairs $u,v$ with a common neighbor in $X$, search for one with $G(u,v)=1$. For each center $w$, apply graph collision with edge queries to the remaining sampled pairs, with the neighbors of $w$ marked. We choose $a$ and $y$ so that vertices with marked degree at most $n/y$ in $H_X$ meet the local degree bound after sampling.
	
	\begin{proposition}[Small marked degrees]\label{prop:low}
		Suppose Lemma~\ref{lem:local} holds with a fixed exponent $1/2\le\alpha\le2/3$ for every constant $c_0>0$. Let $2\le a\le n/2$ and $a^{2-2\alpha}\le y\le x\le n$. Fix $X\in\binom{W}{x}$. Consider the following promise problem on tripartite graphs $G$ with parts $W,U,V$.
		\begin{itemize}
			\item A positive input contains a triangle with center in $X$ or a triangle $(w,u,v)$ with $H_X(u,v)=1$ and $\max\{\ell_{H_X}(u,M_w),\ell_{H_X}(v,M_w)\}\le n/y$.
			\item A negative input contains no triangle and satisfies~\eqref{eq:sample-X}.
		\end{itemize}
		There is a bounded error quantum algorithm for this problem using
		\begin{equation}\label{eq:low}
			\Oh\!\left(ax+\frac{nx}{\sqrt a} +\frac{n^{3/2}}{a^{1-\alpha}}+\frac{n^{3/2}}{\sqrt x}\right)
		\end{equation}
		queries.
	\end{proposition}
	\begin{proof}
		Let $A_U$ and $A_V$ be independent uniform samples from $\binom{U}{a}$ and $\binom{V}{a}$, respectively. For each sampled vertex $i$, query and store the row $G(i,X)$, which specifies its neighbors in $X$. On a positive input, fix a triangle $(w_*,u_*,v_*)$ of either type. We construct a unit flow for this triangle and bound its density relative to uniform sampling as in Definition~\ref{def:density}. Start with independent uniform subsets of size $a-1$ in $U\setminus\{u_*\}$ and $V\setminus\{v_*\}$, respectively. Insert $u_*$ into the left subset and then $v_*$ into the right subset. By Lemma~\ref{lem:insert-subset}, the initial density is $O(1)$ and the first insertion has density $O(n)$. The completed left set has density $n/a$, so the second insertion has density $O(n^2/a)$. Each inserted row costs $x$ queries. Including the initial rows, the query contribution is $O(ax+\sqrt n\,x+nx/\sqrt a)=O(ax+nx/\sqrt a)$.
		After the two insertions, the samples are independently uniform conditional on containing their respective endpoints. Their joint density is $(n/a)^2$.
		
		First consider pairs $(u,v)\in A_U\times A_V$ with $H_X(u,v)=0$. The stored rows identify a common neighbor in $X$ for each such pair, so it suffices to search these pairs for one with $G(u,v)=1$. The OR of these at most $a^2$ entries has positive witness size $O(1)$ and negative witness size $O(a^2)$. By Lemma~\ref{lem:load}, its contribution is $O(\sqrt{(n/a)^2a^2})=O(n)$, which is absorbed by~\eqref{eq:low}. If $w_*\in X$, then $w_*$ is a common neighbor of $u_*$ and $v_*$ in $X$, so this search detects their base edge.
		
		Now suppose $H_X(u_*,v_*)=1$ and both base vertices have marked degree at most $n/y$ for the center $w_*$. Condition on $u_*\in A_U$ and $v_*\in A_V$. For each base vertex, every marked neighbor other than the opposite base vertex belongs to the opposite sample with probability $(a-1)/(n-1)\le a/n$. The expected number of these neighbors in the sample is therefore at most $(n/y)(a/n)=a/y\le a^{2\alpha-1}$. The opposite base vertex is always present, so the expected marked degree in $H_X[A_U,A_V]$ is at most $2a^{2\alpha-1}$, since $\alpha\ge1/2$.
		By Markov's inequality and a union bound, the probability that either degree exceeds $c_0(2a)^{2\alpha-1}$ is $O(1/c_0)$. For a sufficiently large constant $c_0$, conditioning the flow on both degrees satisfying the bound increases the density by at most a constant factor.
		
		For each center $w$, include the graph collision procedure of Lemma~\ref{lem:local}. Each center has sampling probability $1/n$, and the flow uses $w_*$. The graph $H_X[A_U,A_V]$ has $2a$ vertices, so we take $\eta=2a$ and use the same $c_0$. For each vertex $i$ and each edge $ij$ of this graph, let $x_i=G(w,i)$ and $y_{ij}=G(i,j)$. If $G$ contains no triangle, every marked edge $ij$ has $y_{ij}=0$. Thus the input to Lemma~\ref{lem:local} belongs to $D_0$ for every choice of samples and center. For the center $w_*$ and the samples used by the flow, $u_*v_*$ is a marked edge with $y_{u_*v_*}=1$. By the preceding degree bound, this input belongs to $D_1$.
		
		Fix a triangle-free input and a sample $X$ satisfying~\eqref{eq:sample-X}. For each fixed choice of $A_U$ and $A_V$, average over a uniform center $w\in W$. Lemma~\ref{lem:average-pairs} gives
		\begin{equation}\label{eq:mean-collisions}
			\E_w m_{H_X[A_U,A_V]}(M_w) =\frac1n\sum_{w\in W}m_{H_X[A_U,A_V]}(M_w)=\Oh(a^2/x).
		\end{equation}
		For each $w$, Lemma~\ref{lem:local} gives negative witness size $\Oh(a^{2\alpha}+m_{H_X[A_U,A_V]}(M_w))$ at positive witness size $\Oh(1)$. The endpoint samples have density $O((n/a)^2)$ after conditioning on both endpoint degrees satisfying the bound. Selecting $w_*$ contributes a further factor of $n$ in density. Lemma~\ref{lem:load} and~\eqref{eq:mean-collisions} therefore give query contribution
		\[
		\Oh\!\left(\sqrt{\frac{n^3}{a^2} \left(a^{2\alpha}+\frac{a^2}{x}\right)}\right) \le\Oh\!\left(\frac{n^{3/2}}{a^{1-\alpha}}+ \frac{n^{3/2}}{\sqrt x}\right).
		\]
		The algorithm runs the graph collision procedure without computing $m_{H_X[A_U,A_V]}(M_w)$. Adding the costs of learning the neighborhoods in $X$ and searching for a center in $X$ proves~\eqref{eq:low}.
	\end{proof}
	
	\subsection{Triangles with a vertex of large marked degree}\label{subsec:high}
	
	Suppose a triangle $(w_*,u_*,v_*)$ satisfies $H_X(u_*,v_*)=1$ and $\ell_{H_X}(u_*,M_{w_*})>n/y$. A sample of $y$ right vertices is likely to contain a marked neighbor of $u_*$ in $H_X$. We use this fact to restrict the left vertices in the final search. We describe the search with $U$ as the left part. In the second search, $V$ is the left part and $U$ the right part. The centers still belong to $W$.
	
	\paragraph{Identifying left vertices for the final search.}
	Let $Y$ be a uniform sample from $\binom{V}{y}$, independent of $X$. For each center $w$, we restrict the search to left vertices adjacent to $w$ that have a marked neighbor in $H_X$ belonging to $Y$.
	
	\begin{definition}[Indicator for the final search]\label{def:indicator}
		Let $X\subseteq W$ and $Y\subseteq V$. For each $w\in W$, let $f_w:U\to\{0,1\}$ be given by
		\[
		f_w(u)=G(w,u)\ind\{\exists v\in Y:\ G(w,v)H_X(u,v)=1\}.
		\]
	\end{definition}
	
	Thus $f_w(u)=1$ if and only if $u$ is marked by $w$ and has a marked neighbor in $Y$ in the graph $H_X$.
	
	For the fixed triangle, $G(w_*,u_*)=1$. The probability that $Y$ misses all marked neighbors of $u_*$ is at most $\exp(-y\ell_{H_X}(u_*,M_{w_*})/n)<e^{-1}$. Hence $f_{w_*}(u_*)=1$ with probability at least $1-e^{-1}$. A marked neighbor $v\in Y$ of $u_*$ in $H_X$ may differ from $v_*$. The algorithm does not require $G(u_*,v)=1$ for this neighbor.
	
	For fixed $X,Y$, we seek a bounded error decision algorithm that accepts whenever there is a triangle $(w,u,v)$ with $H_X(u,v)=f_w(u)=1$ and rejects every triangle-free input satisfying the sampling bounds below.
	
	We first describe the final search assuming that we know $f_w(u)$ for the sampled left vertices. We then identify the data that we can compute once for all centers and show how a nested quantum walk maintains the remaining data as the sample changes.
	
	\paragraph{Part 1: The final search given the indicators for the left vertices.}
	Let $T\subseteq U$ and $C\subseteq V$ be the sampled sets of left and right vertices. For a fixed center $w$, let $f_w|_T$ denote the restriction of $f_w$ to $T$, represented by the vector $(f_w(u))_{u\in T}$ in the fixed vertex order. Suppose the database contains $T,C$ and $f_w|_T$. We use $f_w|_T$ to restrict the search to pairs $u\in T,v\in C$ with $f_w(u)=1$. Since this condition implies $G(w,u)=1$, for each such pair it remains to check whether $G(w,v)=G(u,v)=1$. Checking both equalities takes at most two queries.
	
	To use the averaging bound from Lemma~\ref{lem:average-pairs}, we need each candidate pair to have few common neighbors in $W$. Using $H_X$ would require us to store rows of length $x$ for this search. We therefore seek a graph containing $H_X$ that we can determine from fewer entries of the adjacency matrix and for which we can still bound the expected number of marked edges over a uniform choice of $w$.
	
	Given $X$, let $X_0$ be a uniform sample from $\binom{X}{y}$. Over both draws, $X_0$ is uniform in $\binom{W}{y}$, since every subset of $W$ of size $y$ belongs to the same number of subsets of size $x$. Hence Lemma~\ref{lem:sample-centers} gives, for each fixed input,
	\begin{equation}\label{eq:sample-X0}
		H_{X_0}(u,v)=1\quad\Longrightarrow\quad \sum_{w\in W}G(w,u)G(w,v)=O\!\left(\frac{n\log n}{y}\right)
	\end{equation}
	simultaneously for all pairs, except with probability at most $n^{-3}$ over the two draws. Since $X_0\subseteq X$, we have $E(H_X)\subseteq E(H_{X_0})$. Thus the final search in $H_{X_0}$ includes the base pair of the fixed triangle. For each sampled vertex $i$, we learn its neighbors in $X_0$ by querying the $y$ entries of $G(i,X_0)$.
	
	For the negative witness bounds in this subsection, we assume that the input contains no triangle and the samples $X,X_0$ satisfy~\eqref{eq:sample-X} and~\eqref{eq:sample-X0}.
	
	Let $|T|=y$ and let $c=|C|$ denote the number of right vertices sampled. It remains to decide whether
	\begin{equation}\label{eq:final-search}
		\exists u\in T,\ v\in C:\quad f_w(u)H_{X_0}(u,v)G(w,v)G(u,v)=1.
	\end{equation}
	Suppose the database also contains the matrices $G(T,X_0)$ and $G(C,X_0)$. These matrices determine $H_{X_0}$ on $T\times C$. Apply Lemma~\ref{lem:condition} with condition $G(w,v)$, candidate list $\{u\in T:f_w(u)H_{X_0}(u,v)=1\}$, and candidate predicate $G(u,v)$. Both the condition and each candidate predicate cost one query. This gives positive witness size $\Oh(1)$ and negative witness size
	\begin{equation}\label{eq:finish-charge}
		O\!\left(c+\sum_{u\in T,v\in C} f_w(u)H_{X_0}(u,v)G(w,v)\right).
	\end{equation}
	Every successful candidate forms a triangle because $f_w(u)=1$ implies $G(w,u)=1$. Conversely, a triangle $(w,u,v)$ with $H_X(u,v)=1$ and $f_w(u)=1$ satisfies~\eqref{eq:final-search} whenever $u\in T$ and $v\in C$.
	
	Since $f_w(u)\le G(w,u)$, the sum in~\eqref{eq:finish-charge} counts at most $m_{H_{X_0}[T,C]}(M_w)$ pairs. For fixed $T,C$, let $w$ be uniform in $W$. By~\eqref{eq:sample-X0}, Lemma~\ref{lem:average-pairs} applies with $S=X_0$, giving
	\begin{equation}\label{eq:mean-final}
		\E_w m_{H_{X_0}[T,C]}(M_w)=\Oh\!\left(\frac{|T||C|}{|X_0|}\right)=\Oh(c).
	\end{equation}
	Here $|T|=|X_0|=y$ and $|C|=c$. The average negative witness size of this search is therefore $\Oh(c)$. To implement it, we need $f_w|_T$ and the matrices $G(T,X_0)$ and $G(C,X_0)$.
	
	\paragraph{Part 2: Preparing the data for the sampled vertices.}
	Computing $f_w(u)$ requires two kinds of information. The row $H_X(u,Y)$ identifies the possible neighbors in $Y$ and is independent of $w$. The entries $G(w,u)$ and $G(w,v)$ for $v\in Y$ specify which vertices are marked. We load the rows first for a set $B$ of left vertices. A nested quantum walk then searches over $w$ and maintains $f_w|_T$ for a smaller set $T\subseteq B$. Loading the rows before the walk lets us reuse them for every center.
	
	\begin{definition}[Data stored for the sampled vertices]\label{def:endpoint-data}
		Let $X_0\subseteq X\subseteq W$ and $Y\subseteq V$. Let $B\subseteq U$ and $C\subseteq V$ have sizes $b$ and $c$, respectively. Let the data stored for $B,C$ consist of
		\[
		G(X,Y),\qquad H_X(B,Y),\qquad G(B,X_0),\qquad G(C,X_0).
		\]
	\end{definition}
	
	For each $u\in B$, the ones in row $u$ of $H_X(B,Y)$ identify the vertices in $N_{H_X}(u)\cap Y$. The matrices $G(B,X_0)$ and $G(C,X_0)$ determine $H_{X_0}[B,C]$ by Definition~\ref{def:pair-graph}. Figure~\ref{fig:two-graphs} shows how we use $H_X[T,Y]$ to decide which vertices of $T$ to retain and $H_{X_0}[T,C]$ to search for a triangle.
	
	\begingroup
	\setlength{\intextsep}{7pt}
	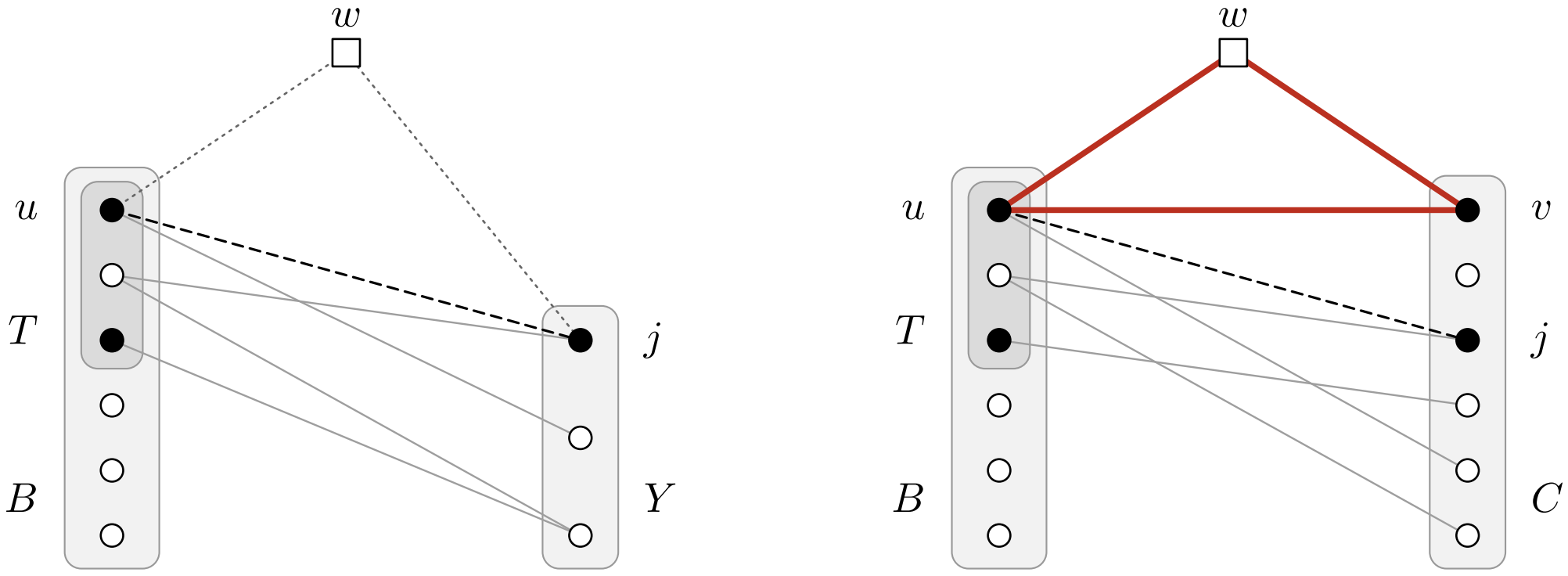
\begin{figure}[H]
		\centering
		\begin{tikzpicture}[figbase]
			\foreach \k/\shift in {a/0,b/7.5} {
				\begin{scope}[xshift=\shift cm]
					\coordinate (\k w) at (1.98,4.08);
					\foreach \i in {1,...,6}
					\coordinate (\k u\i) at (0,{2.75-0.55*(\i-1)});
					\draw[region] (-0.40,-0.28) rectangle (0.40,3.11);
					\draw[region, fill=black!14] (-0.26,1.41) rectangle (0.26,2.99);
					\node[anchor=east] at (-0.49,2.75) {$u$};
					\node[anchor=east] at (-0.49,1.74) {$T$};
					\node[anchor=east] at (-0.49,0.32) {$B$};
				\end{scope}
			}
			\begin{scope}
				\foreach \i in {1,2,3} \coordinate (ay\i) at (3.96,{1.65-0.825*(\i-1)});
				\draw[region] (3.64,-0.28) rectangle (4.28,1.94);
				\node[anchor=west] at (4.36,1.65) {$j$};
				\node[anchor=west] at (4.36,0.32) {$Y$};
				\foreach \i/\j in {1/2,2/1,2/3,3/3} \draw[hedge] (au\i) -- (ay\j);
				\draw[adj] (au1) -- (aw) -- (ay1);
				\draw[medge] (au1) -- (ay1);
				\node[mvtx] at (ay1) {};
				\foreach \i in {2,3} \node[vtx] at (ay\i) {};
				\node at (1.98,-0.76) {(a) $H_X[T,Y]$};
			\end{scope}
			\begin{scope}[xshift=7.5cm]
				\foreach \i in {1,...,6} \coordinate (bc\i) at (3.96,{2.75-0.55*(\i-1)});
				\draw[region] (3.64,-0.28) rectangle (4.28,3.04);
				\node[anchor=west] at (4.36,2.75) {$v$};
				\node[anchor=west] at (4.36,1.65) {$j$};
				\node[anchor=west] at (4.36,0.32) {$C$};
				\foreach \i/\j in {1/5,2/3,2/6,3/4} \draw[hedge] (bu\i) -- (bc\j);
				\draw[medge] (bu1) -- (bc3);
				\draw[tedge] (bw) -- (bu1) -- (bc1) -- cycle;
				\foreach \i in {1,3} \node[mvtx] at (bc\i) {};
				\foreach \i in {2,4,5,6} \node[vtx] at (bc\i) {};
				\node at (1.98,-0.76) {(b) $H_{X_0}[T,C]$};
			\end{scope}
			\foreach \k in {a,b} {
				\node[ctr] at (\k w) {};
				\node[above=2.5pt] at (\k w) {$w$};
				\foreach \i in {1,3} \node[mvtx] at (\k u\i) {};
				\foreach \i in {2,4,5,6} \node[vtx] at (\k u\i) {};
			}
		\end{tikzpicture}
		\caption{\small Both panels show the same center $w$ and sample $T\subseteq B$. Filled circles denote neighbors of $w$ in $G$. (a) The dashed edge $uj$ is marked in $H_X[T,Y]$, so $f_w(u)=1$ even though $G(u,j)=0$. (b) Here $j\in Y\cap C$ and $v\in C\setminus Y$. Both $uj$ and $uv$ belong to $H_{X_0}[T,C]$, but only $uv$ completes a triangle with $w$.}\label{fig:two-graphs}
	\end{figure}
	\endgroup
	
	We load $G(X,Y)$ with $xy$ queries. For each $u\in B$, the Boolean product of $G(u,X)$ with this matrix identifies the vertices in $Y$ that share a neighbor in $X$ with $u$. Its entrywise complement gives the desired row.
	
	\begin{lemma}[Boolean matrix--vector product for $H_X$]\label{lem:row}
		Let $u\in U$, $X\in\binom{W}{x}$ and $Y\in\binom{V}{y}$, where $1\le y\le x\le n$. Given the matrix $G(X,Y)$, a bounded error quantum algorithm computes
		\[
		H_X(u,Y)=\neg\bigl(G(u,X)\odot G(X,Y)\bigr)
		\]
		using $\Oh(\sqrt{xy})$ queries to the row vector $G(u,X)$.
	\end{lemma}
	
	The query bound follows by taking $a=G(u,X)$ and $M=G(X,Y)$ in the algorithm of Jeffery, Kothari, and Magniez~\cite[arXiv version, Section~4.1]{JKM12} as specialized in Section~\ref{par:boolean-product}.
	
	\paragraph{Setup and insertion costs.}
	By Lemma~\ref{lem:row}, loading the data for a left vertex uses $\Oh(\sqrt{xy}+y)=\Oh(\sqrt{xy})$ queries, since $y\le x$. Loading the data for a right vertex uses $O(y)$ queries.
	
	On a positive input, fix a triangle $(w_*,u_*,v_*)$ with $H_X(u_*,v_*)=1$ and $f_{w_*}(u_*)=1$. Assume $b,c\le n/2$. To construct the flow for this triangle, sample $b-1$ vertices from $U\setminus\{u_*\}$ and $c-1$ vertices from $V\setminus\{v_*\}$ uniformly and independently. Then insert $u_*$ into the left sample and $v_*$ into the right sample. Apply Lemma~\ref{lem:insert-subset} first to the left set and then to the right set. Under uniform sampling, the initial left set omits $u_*$ with probability at least $1/2$, and the initial right set omits $v_*$ with probability at least $1/2$. The first insertion has density bound $O(n)$, and the completed left set has density $n/b$. Selecting the fixed right endpoint therefore gives density bound $O(n^2/b)$ for the second insertion. The setup and insertion contributions to the query bound, excluding the initial $xy$ queries, are
	\begin{equation}\label{eq:endpoints}
		\Oh\!\left(b\sqrt{xy}+cy+\sqrt{nxy}+\frac{ny}{\sqrt b}\right).
	\end{equation}
	
	Once the rows have been loaded, the density of $(B,C)$ is $n^2/(bc)$. We use a nested quantum walk to decide the condition on the transition from $(B,C)$ to the sink. Thus Lemma~\ref{lem:load} contributes a factor $n/\sqrt{bc}$ to the query cost of the walk. The walk itself searches over the center.
	
	\paragraph{Part 3: The database for the nested walk.}\label{par:sample-indicators}
	Fix $B,C$ and the data of Definition~\ref{def:endpoint-data}. Let $H=H_X[B,Y]$ and assume $2y\le b$ and $8b\le y^2$. When a vertex $u$ enters $T$, we need to compute $f_w(u)$. Even when we know $H$, a direct search for a marked neighbor of $u$ may involve all $y$ vertices of $Y$ and cost $O(\sqrt y)$ queries.
	
	To reduce this cost, we reuse information from the initial list of marked edges between $T$ and $Y$. The outer walk chooses $w$ and $A\subseteq B$. The inner walk varies $T$ while keeping $A\subseteq T$ fixed, so the marked edges incident to $A$ remain unchanged.
	
	\begin{definition}[Database for the nested walk]\label{def:walk-data}
		Let $1\le r\le y/2$. The outer walk is on the complete graph with vertex set $W\times\binom{B}{r}$. At an outer vertex $(w,A)$, let $Z=\bigcup_{u\in A\cap M_w}N_H(u)\subseteq Y$. The inner walk is on $J(B\setminus A,y-r)$. For an inner vertex $S$, let $T=A\cup S$. In addition to the data of Definition~\ref{def:endpoint-data}, the database contains
		\[
		D_{w,A,S}=\bigl(G(w,A),G(w,Z),f_w|_T\bigr).
		\]
		The vertex $(w,A,S)$ is marked if and only if~\eqref{eq:final-search} holds for $w,T,C$.
	\end{definition}
	
	The graph $H$ and the row $G(w,A)$ determine $Z$. Each $v\in Z$ has a marked neighbor in $A$, so $G(w,v)=1$ exactly when the list contains an edge from $A$ to $v$. Conversely, $G(w,A)$ and $G(w,Z)$ determine all marked edges incident to $A$. Figure~\ref{fig:sample} shows how the walk uses $G(w,Z)$ to update $T$.
	
	\begingroup
	\setlength{\intextsep}{6pt}
	\begin{figure}[H]
		\centering
		\begin{minipage}[c]{0.346\textwidth}
			\centering
			\begin{tikzpicture}[figbase,yscale=0.78]
				\coordinate (a1) at (0,3.95); \coordinate (a2) at (0,3.4);
				\coordinate (t1) at (0,2.85); \coordinate (t2) at (0,2.4);
				\coordinate (t3) at (0,1.95); \coordinate (t4) at (0,1.5);
				\coordinate (u)  at (0,0.38);
				\foreach \i/\y in {1/4.05,2/3.5,3/2.95,4/2.2,5/1.65,6/1.1} \coordinate (j\i) at (3.6,\y);
				\draw[region] (-0.37,1.21) rectangle (0.37,4.33);
				\draw[region, fill=black!14] (-0.25,3.14) rectangle (0.25,4.21);
				\draw[region, fill=black!14] (3.34,2.7) rectangle (3.86,4.3);
				\node[anchor=east] at (-0.5,3.68) {$A$};
				\node[anchor=east] at (-0.5,2.15) {$T$};
				\node at (3.6,4.68) {$Y$};
				\node[anchor=west] at (3.95,3.5) {$Z$};
				\draw[-{Stealth[length=4.5pt]}, line width=0.5pt, draw=black!60] (0,0.56) -- (0,1.13);
				\foreach \a/\b in {a2/j4,t1/j1,t2/j6,u/j2} \draw[hedge] (\a) -- (\b);
				\foreach \b in {j1,j2,j3} \draw[draw=black, line width=0.6pt] (a1) -- (\b);
				\foreach \b in {j4,j5} \draw[draw=black, line width=1.1pt] (u) -- (\b);
				\foreach \v in {a1,t1,u,j1,j3,j5} \node[mvtx] at (\v) {};
				\foreach \v in {a2,t2,t3,t4,j2,j4,j6} \node[vtx] at (\v) {};
				\node[left=3pt] at (u) {$u$};
			\end{tikzpicture}
		\end{minipage}\hfill
		\begin{minipage}[c]{0.62\textwidth}
			\caption{\small Updating $T$ for a fixed center $w$. Filled circles represent marked vertices and the lines represent edges of $H_X$. For each shaded vertex $v\in Z$, the algorithm knows whether $v$ is marked. When $u$ enters $T$, we already know that its only neighbor in $Z$ is unmarked. We therefore search the two remaining neighbors of $u$ (bold edges).}\label{fig:sample}
		\end{minipage}
	\end{figure}
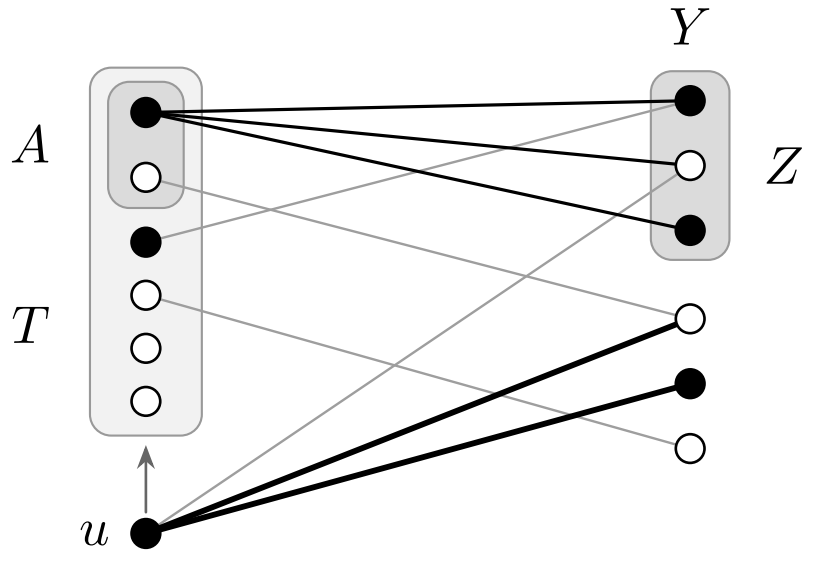
	\endgroup
	
	\Needspace{14\baselineskip}
	\paragraph{Part 4: Amortized cost of the nested walk.}
	\begin{lemma}[Nested quantum walk for fixed $B$ and $C$]\label{lem:nested-search}
		Let $1\le y\le x\le n$, $2y\le b\le n$, $8b\le y^2$ and $1\le c\le n$. Fix $X\in\binom{W}{x}$, $X_0\in\binom{X}{y}$, $Y\in\binom{V}{y}$, $B\in\binom{U}{b}$ and $C\in\binom{V}{c}$. Given the data of Definition~\ref{def:endpoint-data}, consider the decision problem
		\[
		\exists w\in W,\ u\in B,\ v\in C:\quad f_w(u)H_{X_0}(u,v)G(w,v)G(u,v)=1.
		\]
		The walk of Definition~\ref{def:walk-data} with $r=\lfloor(by)^{1/3}\rfloor$ gives a dual adversary solution with $w_+(z')=\Oh(1)$ on every positive input and
		\[
		w_-(z)=\Oh\!\left(n\left[\frac{y^{8/3}}{x^{2/3}}+(by)^{2/3}+\frac{bc}{y}\right]\right)
		\]
		on every triangle-free input satisfying~\eqref{eq:sample-X} and~\eqref{eq:sample-X0}.
	\end{lemma}
	\begin{proof}
		We apply Lemma~\ref{lem:nested-walk}, initially keeping $1\le r\le y/2$ arbitrary. At stationarity $w$ and $A$ are independent and uniform, and $S$ is uniform in $\binom{B\setminus A}{y-r}$ given $(w,A)$. Thus $T$ is uniform in $\binom{B}{y}$ by symmetry and independent of $w$.
		
		\par\medskip\noindent\textbf{Marked fractions and spectral gap.}
		Fix a solution $(w,u,v)$. For every $A$, the fraction of $S$ for which $u\in T$ is one if $u\in A$ and $(y-r)/(b-r)$ otherwise. All these vertices are marked. Thus every $(w,A)$ with this center is marked. Conversely, every marked outer vertex has a solution with its center, so the same lower bound applies at every marked outer vertex. We may take
		\[
		\varepsilon_0=\frac1n,\qquad
		\varepsilon_1=\frac{y-r}{b-r}\ge\frac{y}{2b},\qquad
		\delta=\frac{b-r}{(y-r)(b-y)}=\Theta(1/y).
		\]
		
		\par\medskip\noindent\textbf{Setup.}
		First load $G(w,A)$ with $r$ queries and determine $Z$. Then list the marked edges of $H_X[T,Y]$ using Corollary~\ref{cor:listing}. Their left endpoints are exactly the vertices $u\in T$ with $f_w(u)=1$. The right endpoints of the listed edges incident to $A$ form $Z\cap M_w$, so we also know the entire row $G(w,Z)$. Copy $f_w|_T$ and $G(w,Z)$ in the fixed vertex order and reverse the listing.
		
		By Lemma~\ref{lem:loading}, loading $G(w,A)$ has negative witness size $O(r^2)$. For fixed $T$, let $k_w=\max\{1,m_{H_X[T,Y]}(M_w)\}$. Corollary~\ref{cor:listing} with $\eta=2y$ bounds the negative witness size of the listing by $\Oh(y^{4/3}k_w^{2/3})$. The entire setup has positive witness size $\Oh(1)$ on every input.
		
		Since $w$ is uniform given $T$, equation~\eqref{eq:sample-X} and Lemma~\ref{lem:average-pairs} give $\E_w k_w=\Oh(1+y^2/x)$. By Jensen's inequality for the concave function $t\mapsto t^{2/3}$, $\E_w[k_w^{2/3}]\le(\E_w k_w)^{2/3}$. This bound holds for every $T$, so averaging over $T$ as well gives
		\[
		\mathcal S(z)=\Oh\!\left(r^2+y^{4/3}(1+y^2/x)^{2/3}\right)
		=\Oh\!\left(r^2+y^{4/3}+\frac{y^{8/3}}{x^{2/3}}\right).
		\]
		
		\par\medskip\noindent\textbf{Inner update.}
		For $u\in B\setminus A$, let $d_u=|N_H(u)\setminus Z|$. First query $G(w,u)$. If $G(w,u)=0$, then $f_w(u)=0$. Otherwise, if $G(w,v)=1$ for some $v\in N_H(u)\cap Z$, the stored row gives $f_w(u)=1$ without further queries. In the remaining case, $f_w(u)=1$ exactly when $N_H(u)\setminus Z$ contains a marked vertex. Searching this set takes $O(\sqrt{d_u})$ queries with bounded error and no queries if $d_u=0$.
		
		Apply Lemma~\ref{lem:loading} to the search conditional on the stored data and $G(w,u)$, tensoring the witnesses with these values. Retain $f_w(u)$ and uncompute the temporary query result. This gives an update valid on every input pair, with
		\[
		w_+=O(1),\qquad w_-=O\!\left(1+G(w,u)d_u\right).
		\]
		A swap reverses this update for the departing vertex and applies it for the arriving vertex. The two stored rows and all other indicators stay unchanged. Thus the positive witness bound holds on every inner edge.
		
		To average the negative witness size, fix the input and $w$. We use the argument of Lemma~\ref{lem:sample-delete}, now sampling $A$ without replacement from $B$. For $v\in Y$ let $j_v=|N_H(v)\cap M_w|$. The vertex $v$ lies outside $Z$ exactly when $A$ misses these $j_v$ vertices. Hence
		\[
		\Pr_A[v\notin Z]=\frac{\binom{b-j_v}{r}}{\binom br}\le e^{-rj_v/b}.
		\]
		Counting the remaining incidences from the right and using $t e^{-rt/b}\le b/(er)$ for $t\ge0$ gives
		\[
		\E_A\sum_{u\in B\setminus A}G(w,u)d_u
		=\sum_{v\in Y}j_v\Pr_A[v\notin Z]\le\frac{by}{er}.
		\]
		Here a marked vertex in $A$ has no neighbor outside $Z$. For a step of the Johnson walk at stationarity, conditional on $A$, the departing and arriving vertices are each uniform in $B\setminus A$. The sum of their costs is symmetric under reversal. Since $b-r=\Theta(b)$, we obtain $\mathcal U(z)=O(1+y/r)$.
		
		\par\medskip\noindent\textbf{Checking.}
		The database contains $f_w|_T$ and the rows needed in Part 1. Checking~\eqref{eq:final-search} therefore has positive witness size $\Oh(1)$ at every marked vertex. Since $w$ is uniform given $T$, equations~\eqref{eq:finish-charge} and~\eqref{eq:mean-final} give $\mathcal C(z)=\Oh(c)$.
		
		\par\medskip\noindent\textbf{Total cost.}
		Lemma~\ref{lem:nested-walk} gives $w_+(z')=\Oh(1)$ and
		\[
		w_-(z)=\Oh\!\left(n\left[
		r^2+y^{4/3}+\frac{y^{8/3}}{x^{2/3}}
		+b\left(1+\frac yr\right)+\frac{bc}{y}\right]\right).
		\]
		Balancing $r^2$ against $by/r$ gives $r=\lfloor(by)^{1/3}\rfloor$, which is at most $y/2$ by $8b\le y^2$. The same assumption gives $b\le(by)^{2/3}$, and $b\ge2y$ gives $y^{4/3}\le(by)^{2/3}$. This proves the bound.
	\end{proof}
	
	\paragraph{Part 5: Completing the decision algorithm for large marked degree.}
	For each pair $B,C$, use the decision witnesses of Lemma~\ref{lem:nested-search} for the transition to the sink. Tensor them with the stored data of Definition~\ref{def:endpoint-data} as described after Lemma~\ref{lem:load}.
	
	\begin{algorithm}[H]
		\caption{Search for a triangle with an endpoint of large marked degree}\label{alg:high}
		\small
		\textbf{Input:} Fixed samples $X,X_0,Y$ with $X_0\subseteq X$, and sizes $b,c,y$.\\
		\textbf{Output:} A graph composition instance for the decision problem of Proposition~\ref{prop:high}.
		\begin{steps}
			\item Load $G(X,Y)$. For subsets of $U$ and $V$ of sizes $b-1$ and $c-1$, store the data of Definition~\ref{def:endpoint-data}. Extend the subsets to $B,C$ of sizes $b,c$ and load the new rows as in Part 2.
			\item For each $B,C$, take the outer walk on $W\times\binom{B}{r}$ with $r=\lfloor(by)^{1/3}\rfloor$. At $(w,A)$ use the inner walk on $J(B\setminus A,y-r)$ with the database of Definition~\ref{def:walk-data}.
			\item Mark $(w,A,S)$ by the search in Part 1 with $T=A\cup S$. Use the nested search of Lemma~\ref{lem:nested-search} on the transition to the sink and compose the stages by Lemma~\ref{lem:load}.
		\end{steps}
	\end{algorithm}
	\Needspace{9\baselineskip}
	\begin{proposition}[Large marked degree]\label{prop:high}
		Let $1\le y\le x\le n$, $2y\le b$, $8b\le y^2$, and $1\le b,c\le n/2$. Fix $X\in\binom{W}{x}$, $X_0\in\binom{X}{y}$ and $Y\in\binom{V}{y}$. Consider the following promise problem on tripartite graphs $G$ with parts $W,U,V$.
		\begin{itemize}
			\item A positive input contains a triangle $(w,u,v)$ satisfying $H_X(u,v)=f_w(u)=1$.
			\item A negative input contains no triangle and satisfies~\eqref{eq:sample-X} and~\eqref{eq:sample-X0}.
		\end{itemize}
		The bounded error quantum query complexity of this problem is
		\begin{equation}\label{eq:high}
			\Oh\!\left(xy+b\sqrt{xy}+cy+\sqrt{nxy}+\frac{ny}{\sqrt b} +\frac{n^{3/2}}{\sqrt{bc}}\left[\frac{y^{4/3}}{x^{1/3}}+(by)^{1/3}\right] +\frac{n^{3/2}}{\sqrt y}\right).
		\end{equation}
	\end{proposition}
	
	\begin{proof}
		On a positive input, fix a triangle $(w_*,u_*,v_*)$ satisfying the promise. The flow in Part 2 reaches only pairs $B,C$ with $u_*\in B$ and $v_*\in C$. Since $H_X(u_*,v_*)=1$ implies $H_{X_0}(u_*,v_*)=1$, this triangle satisfies the condition of Lemma~\ref{lem:nested-search} for every such pair. Conversely, every solution gives a triangle by Part 1. Thus the transition to the sink in Algorithm~\ref{alg:high} is valid on every pair of inputs required by Lemma~\ref{lem:load}.
		
		Loading $G(X,Y)$ costs $xy$ queries. Equation~\eqref{eq:endpoints} gives the next four terms in~\eqref{eq:high}. The last stage has density $n^2/(bc)$, and the bounds of Lemma~\ref{lem:nested-search} hold uniformly over $B,C$. By Lemma~\ref{lem:load}, its contribution is
		\[
		\Oh\!\left(\frac{n}{\sqrt{bc}}\sqrt{n\left[\frac{y^{8/3}}{x^{2/3}}+(by)^{2/3}+\frac{bc}{y}\right]}\right)
		=\Oh\!\left(\frac{n^{3/2}}{\sqrt{bc}}\left[\frac{y^{4/3}}{x^{1/3}}+(by)^{1/3}\right]+\frac{n^{3/2}}{\sqrt y}\right).
		\]
		Adding the contributions proves~\eqref{eq:high}.
	\end{proof}
	
	\subsection{Proof of the main theorem}\label{sec:balance}
	
	We first give the reduction for a general exponent $\alpha$. This separates the use of graph collision from the choice of sample sizes.
	
	\begin{theorem}[Reduction to graph collision with edge queries]\label{thm:reduction}
		Let $187/300\le\alpha\le2/3$. Suppose that for every constant $c_0>0$ the conclusion of Lemma~\ref{lem:local} holds with this $\alpha$ and degree threshold $c_0\eta^{2\alpha-1}$. Then triangle finding on a simple undirected graph with $n$ vertices has a bounded error quantum algorithm using $\Oh(n^t)$ queries to the adjacency matrix, where $t=\frac54-\frac{2-3\alpha}{4(76-75\alpha)}$.
	\end{theorem}
	\begin{proof}
		
		Algorithm~\ref{alg:outer} first draws the center samples, then draws one vertex sample from $U$ and one from $V$ for the two choices of left part. For fixed samples it runs the graph composition constructions of Propositions~\ref{prop:low} and~\ref{prop:high}. Inside these constructions, the sampled subsets label the vertices of the composition graphs and, in Proposition~\ref{prop:high}, the states of the nested walk. We next prove correctness for every input and then choose the sample sizes.
		
		\begin{algorithm}[H]
			\caption{Triangle decision}\label{alg:outer}
			\small
			\textbf{Input:} A tripartite adjacency oracle with parts $W,U,V$ of size $n$.
			\begin{steps}
				\item Choose $X$ uniformly from $\binom{W}{x}$, then $X_0$ uniformly from $\binom{X}{y}$. Independently sample $y$ vertices uniformly without replacement from each of $V$ and $U$, for the searches with $U$ and $V$ on the left, respectively. Each subset serves as $Y$ in its own search.
				\item Run the decision algorithm of Proposition~\ref{prop:low} for triangles centered in $X$ and triangles with two base vertices of small marked degree.
				\item Run the decision algorithm of Proposition~\ref{prop:high} with each of $U,V$ as the left part.
				\item For these samples, reduce the error of each decision algorithm to a sufficiently small constant by independent repetition and majority vote. Repeat the entire procedure with new samples a constant number of times. Accept if any decision algorithm accepts in any repetition.
			\end{steps}
		\end{algorithm}
		
		\paragraph{Correctness of the decision algorithm.}
		For each fixed choice of samples, graph composition gives a decision algorithm for each of the stated promise problems. The same query bounds hold for every choice of the samples. On a fixed triangle-free input, a union bound over the two sampling estimates shows that~\eqref{eq:sample-X} and~\eqref{eq:sample-X0} hold together except with probability $O(n^{-3})$ over $X,X_0$. Whenever both sampling conditions hold, the input belongs to the negative domain of all three decision algorithms, so each rejects with its stated success probability.
		
		If a positive input has a triangle centered in $X$, its base pair supplies a positive witness for the first search in Proposition~\ref{prop:low}. Otherwise fix any triangle $(w,u,v)$. Then $H_X(u,v)=1$, since any common neighbor in $X$ would form a triangle with the same base edge. If the marked degrees of both endpoints are at most $n/y$, the decision algorithm of Proposition~\ref{prop:low} has a positive witness. Otherwise one endpoint has marked degree greater than $n/y$. With that endpoint $u$ in the left part, the independent sample $Y$ gives $f_w(u)=1$ with probability at least $1-e^{-1}$. The corresponding decision algorithm of Proposition~\ref{prop:high} then has a positive witness.
		
		Thus, if $G$ contains a triangle, then with probability at least $1-e^{-1}$ over the choice of samples, $G$ belongs to the positive domain of at least one of the three decision algorithms. Independent repetitions with new samples raise the acceptance probability above $2/3$. On a triangle-free input, the sampling bounds fail with probability $O(n^{-3})$ per repetition. Taking the error of each decision algorithm sufficiently small makes the total probability of accepting in any repetition at most $1/3$ for all sufficiently large $n$.
		
		\paragraph{Choosing the sizes.}
		At $\alpha=2/3$, the sizes $x=y=n^{1/2}$ and $a=b=c=n^{3/4}$ give a query bound of $\Oh(n^{5/4})$. To see how a smaller $\alpha$ improves the bound, let $t$ denote the target exponent and let $\delta=5/4-t$.
		
		Increasing $x$ reduces the average cost of listing marked edges, but increases the cost $ax$ of learning the neighbors of the sampled vertices in $X$. We derive a lower bound on $x$ from the first cost and an upper bound from the second together with graph collision. We compare exponents of $n$, suppressing constants and polylogarithmic factors.
		
		\Needspace{5\baselineskip}
		The final search contributes $n^{3/2}/\sqrt y$, and loading the data for $B$ and $C$ costs $b\sqrt{xy}$ and $cy$, respectively. Requiring each cost to be at most $n^t$ gives
		\[
		y\ge n^{3-2t},\qquad b\le\frac{n^t}{\sqrt{xy}},\qquad c\le\frac{n^t}{y}.
		\]
		Substituting the upper bounds on $b$ and $c$ into the term for listing marked edges in~\eqref{eq:high} gives
		\[
		\frac{n^{3/2}y^{4/3}}{\sqrt{bc}\,x^{1/3}} \ge n^{3/2-t}x^{-1/12}y^{25/12}.
		\]
		Requiring the last expression to be at most $n^t$ gives $x\ge n^{18-24t}y^{25}\ge n^{93-74t}$.
		
		In the other direction, the graph collision term $n^{3/2}/a^{1-\alpha}$ requires $a\ge n^{(3/2-t)/(1-\alpha)}$, while $ax\le n^t$. Together, these imply $x\le n^t/a\le n^{\,t-(3/2-t)/(1-\alpha)}$. Thus $n^{93-74t}\le x\le n^{\,t-(3/2-t)/(1-\alpha)}$. For $\alpha<1$, the exponent on the left decreases with $t$, while the exponent on the right increases. The interval first becomes nonempty when the two exponents agree. This gives
		\begin{equation}\label{eq:balanced-t}
			\delta=\frac{2-3\alpha}{4(76-75\alpha)},\qquad t=\frac54-\delta.
		\end{equation}
		
		To attain equality in these bounds, let
		\[
		x=n^{93-74t},\qquad y=n^{3-2t},\qquad a=\frac{n^t}{x},\qquad b=\frac{n^t}{\sqrt{xy}},\qquad c=\frac{n^t}{y}.
		\]
		In terms of $\delta$, these sizes are
		\begin{equation}\label{eq:outer-choice}
			x=n^{1/2+74\delta},\quad y=n^{1/2+2\delta},\quad a=n^{3/4-75\delta},\quad b=n^{3/4-39\delta},\quad c=n^{3/4-3\delta}.
		\end{equation}
		Before rounding, the six terms used to determine these sizes satisfy
		\[
		ax=\frac{n^{3/2}}{a^{1-\alpha}}=b\sqrt{xy}=cy =\frac{n^{3/2}y^{4/3}}{\sqrt{bc}\,x^{1/3}}=\frac{n^{3/2}}{\sqrt y}=n^t.
		\]
		To bound the remaining terms, first observe that $nx/\sqrt a\le ax$ if and only if $a\ge n^{2/3}$. By~\eqref{eq:balanced-t} and~\eqref{eq:outer-choice}, this is equivalent to $\alpha\ge187/300$, which explains the lower endpoint in the theorem.
		
		Since $\delta\ge0$, we have $x\ge y\ge\sqrt n$ and hence $a\le b\le c$. Moreover, $x=n^t/a\le n^{5/4-2/3}=o(n^{2/3})$ and $c=n^t/y\le n^{3/4}$. Thus
		\[
		\sqrt n\le y\le x=o(n^{2/3}),\qquad n^{2/3}\le a\le b\le c\le n^{3/4}.
		\]
		In particular, $xy\ge n$ and $y\le a$ for sufficiently large $n$. The remaining costs of preparing the data for the sampled vertices therefore satisfy
		\[
		\frac{ny}{\sqrt b}\le\frac{nx}{\sqrt a}\le ax,\qquad \sqrt{nxy}\le xy\le ax.
		\]
		Since $y\le x$, we also have $n^{3/2}/\sqrt x\le n^{3/2}/\sqrt y$. Finally, $x\le a\le b\le c$ for sufficiently large $n$, so $bx\le c^2$. Combining this with $c^2\le n^{3/2}\le y^3$ gives $(by)^{1/3}\le y^{4/3}/x^{1/3}$. Thus the cost of loading $G(w,A)$ and updating the indicators in~\eqref{eq:high} is bounded by the cost of listing the marked edges.
		
		The equality $n^{3/2}/a^{1-\alpha}=n^{3/2}/\sqrt y$ gives $a^{2-2\alpha}=y$ before rounding. Round $a,b,c$ down and $x,y$ up. This preserves $a^{2-2\alpha}\le y\le x$. Since $y=o(b)$, $b=o(y^2)$ and $a,b,c=o(n)$, the inequalities $2y\le b$, $8b\le y^2$ and $a,b,c\le n/2$ hold after rounding for sufficiently large $n$. Rounding changes each cost by at most a constant factor. Propositions~\ref{prop:low} and~\ref{prop:high} therefore give a triangle detection algorithm using $\Oh(n^t)$ queries. Lemma~\ref{lem:detection-to-finding} gives the same query bound for triangle finding.
	\end{proof}
	
	\begin{proof}[Proof of Theorem~\ref{thm:main}]
		By Lemma~\ref{lem:local}, Theorem~\ref{thm:reduction} applies with $\alpha=92/139$. Substituting this value in~\eqref{eq:balanced-t} gives $\delta=1/7328$, as claimed.
	\end{proof}
	
	\section*{Acknowledgments}
	
	We would like to thank Fr\'ed\'eric Magniez and Sebastian Zur for motivating discussions.
	
	AC is supported by ARIA grant PR-SCTR-00292, and ERC Grant 101163189. ASG received support from the National Science Foundation (grant 26-17356). FLG is supported by JSPS KAKENHI grants JP24H00071 and JP25K24674, MEXT Q-LEAP grant JPMXS0120319794, JST ASPIRE grant JPMJAP2302, and JST CREST grant JPMJCR24I4. SP acknowledges support from the Dutch Ministry of Education, Culture, and Science through Gravitation project ``Challenges in Cyber Security - 024.006.037'' for this work. XZ is supported by NSERC Grant RGPIN-2024-06493.
	
	\clearpage
	\begingroup
	\small
	\raggedright
	\phantomsection
	\addcontentsline{toc}{section}{References}
	\bibliographystyle{alphaurl}
	\bibliography{triangle_finding_draft}
	\endgroup
\end{document}